\documentclass[10pt,twocolumn,letterpaper]{article}

\usepackage[pagenumbers]{cvpr} 

\definecolor{cvprblue}{rgb}{0.21,0.49,0.74}
\usepackage[pagebackref,breaklinks,colorlinks,allcolors=cvprblue]{hyperref}
\usepackage{amsmath,amssymb,amsfonts}

\usepackage{algorithm}
\usepackage{algorithmic}

\usepackage{graphicx}
\usepackage{multirow}
\usepackage{makecell}
\usepackage[table]{xcolor}
\usepackage{placeins}

\def\confName{CVPR}
\def\confYear{2027}

\title{Long-Form Joint Speech and Gesture Synthesis from Text with Diffusion Forcing}

\author{Sen Yan\textsuperscript{1}
{\'E}va Sz{\'e}kely\textsuperscript{1}
Jonas Beskow\textsuperscript{1}
Gustav Eje Henter\textsuperscript{1}\\
\textsuperscript{1}Department of Speech, Music, and Hearing,\\ 
KTH Royal Institute of Technology, Stockholm, Sweden\\
{\tt\small senyan@kth.se, szekely@kth.se, beskow@kth.se, ghe@kth.se}
}

\begin{document}
\maketitle
\begingroup
\renewcommand\thefootnote{}
\footnotetext{Project page: \url{https://yansen0508.github.io/Mahjong-project-page/}}
\endgroup
\begin{abstract}
Humans engaged in face-to-face conversation utilize both speech and gesture for communication, motivating recent research into systems that jointly synthesize speech audio and 3D hand-and-body gesture motion from input text. 
However, maintaining coherent multimodal generation over extended durations remains challenging.
In response, we present Mahjong, a unified flow-matching framework for jointly generating long-form speech and 3D gestures directly from text. We develop a three-tier noise schedule inspired by Diffusion Forcing to enable stable chunk-wise autoregressive continuation. Mahjong also supports voice and gesture-style imitation.
Extensive evaluations against nine speech-driven gesture-generation (SDG) systems and two text-conditioned joint speech-and-gesture-generation (TTSG) systems demonstrate high speech quality, strong gesture-generation performance relative to TTSG systems, and competitive gesture synthesis quality and cross-modal alignment compared with SDG systems.
Further results show effective voice and gesture-style imitation, stable per-segment generation quality, and temporal continuity at segment boundaries in long-form synthesis.
\end{abstract}    
\begin{figure*}[t]
    \centering
    \includegraphics[width=0.92\linewidth]{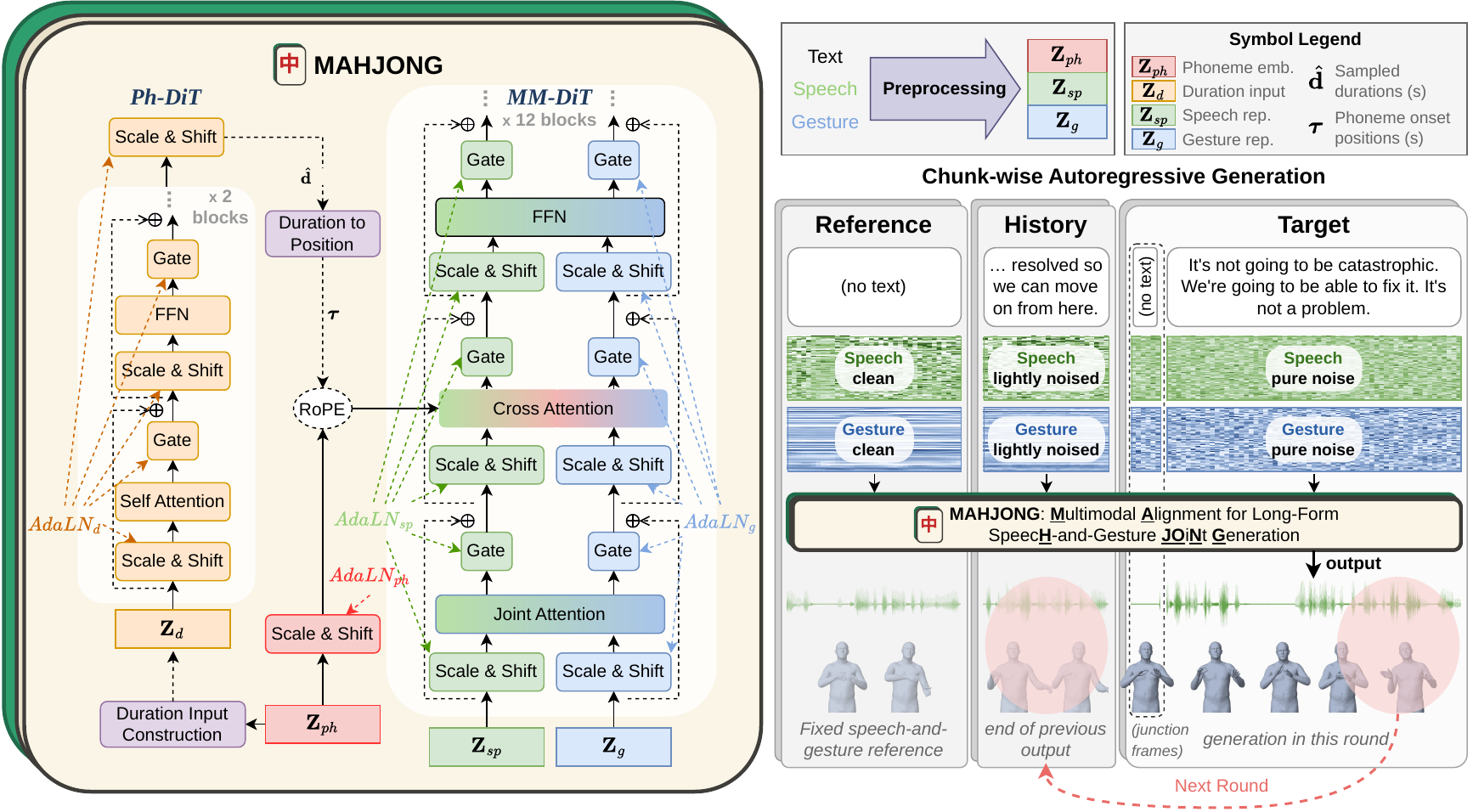}
    
\caption{
Overview of the Mahjong architecture (left) and chunk-wise autoregressive generation (right).
RoPE is applied to both attention mechanisms. For clarity, the RoPE connection to joint self-attention is omitted from the diagram.
}
    \label{fig:architecture}
\end{figure*}
\section{Introduction}
\label{sec:intro}
Human communication is inherently multimodal. Beyond the lexical and non-lexical content of speech,
co-speech gestures in embodied communication provide additional visual cues that not only reinforce the spoken content, but also can complement and add to it
\cite{mcneill1992hand,holler2019multimodal,kendon1997gesture}. 
The presence of this additional visual modality is known to enhance both human-human and human-computer interaction \cite{nyatsanga2023comprehensive}.
Consequently, generating speech and gestures jointly from text is an important capability for expressive virtual humans \cite{alexanderson2020generating,wang2021integrated} and conversational agents \cite{vibes}.

In conventional speech-driven 3D gesture generation (SDG), gesture motion is generated from a given speech signal, which could either be recorded human speech or produced by a separate text-to-speech (TTS) system.
Although this setup allows gestures to be conditioned on linguistic and acoustic speech cues, it does not inherently allow speech and gestures to be planned jointly \cite{mehta2024fake,matchttsg}.
In contrast, text-conditioned joint speech-and-gesture generation (TTSG) generates both speech and gesture modalities from a shared text input, offering the possibility of coordinating their content, timing, and expressive characteristics during generation \cite{gelina,dualtrack}.

However, extending joint generation to long durations introduces additional challenges.
Even for speech alone, maintaining speaker characteristics over extended generation is challenging, as illustrated by reference-conditioned TTS \cite{le2023voicebox} and long-form speech continuation \cite{park2025longform}. 
Related work on long-form joint audio-video generation further highlights the need to preserve the quality and temporal consistency of each modality while maintaining cross-modal synchronization \cite{encore,mutualforcing}. Similar challenges arise in TTSG: degradation in either modality can undermine cross-modal coordination, while errors carried forward through autoregressive context may affect subsequent segments. 

To address these challenges, we present Mahjong, a unified TTSG framework supporting long-form, coherent multimodal generation. 
It comprises two jointly trained Diffusion Transformers (DiTs) \cite{dit}: a phoneme-duration DiT that predicts durations for the phoneme sequence of the input text, and a multimodal DiT \cite{cogvideox} that jointly generates speech and gesture, and uses RoPE \cite{rope} to align phonemes, speech, and gestures on a shared temporal axis; cf.\ \cite{dyadit}. 

Inspired by Diffusion Forcing (DF) \cite{diffusionforcing,DF2}, we develop a three-tier noise schedule for both the training and synthesis stages in chunk-wise autoregressive output generation. 
This scheme distinguishes between clean reference segments, lightly noised historical context, and noisy generation targets, a setup we show enables stable generation of long speech-and-gesture sequences.
The clean reference segments also support ``zero-shot'' (i.e., reference-conditioned) voice and gesture-style imitation, similar to \cite{gelina}.
Given approximately five seconds of speech and gesture reference data, it can directly generate new speech and gestures that mimic the reference speaker's voice characteristics and gesture style, without speaker-specific fine-tuning.
Following \cite{imf}, our proposed approach also supports built-in Classifier-Free Guidance (CFG) without requiring additional forward passes during the synthesis stage.

We conduct extensive evaluations on BEAT2 \cite{emage} and Seamless Interaction \cite{seamless}, covering long-form generation stability, whole-recording quality, segment-boundary continuity, and reference-conditioned imitation. Per-segment evaluations show no pronounced degradation in speech or gesture quality as generation progresses. 
Comparisons with leading SDG and TTSG models demonstrate that Mahjong achieves the lowest Fr\'echet Gesture Distance (FGD) \cite{fgd}, along with competitive subjective motion realism and perceptible speech--gesture correspondence (following \cite{genea}). 
Further analyses show plausible acoustic transitions and smooth gesture motion across generated segment boundaries. 
Finally, reference-conditioned evaluations show effective voice and gesture-style imitation, including imitation for unseen speakers on Seamless Interaction \cite{seamless}.


In summary, our main contributions are:
\begin{itemize}
    \item the first work that (to the best of our knowledge) considers long-form joint generation of speech audio and 3D gesture motion from text, and
    \item a three-tier Diffusion Forcing-based scheme enabling stable and coherent chunked long TTSG output generation.
\end{itemize}

\section{Related Work}
\label{sec:relatedwork}
In addition to synthesizing speech audio, embodied spoken conversational technologies for virtual agents or social robots require the ability to generate non-vocal (visual) expression---in this paper, 3D gesture motion of the head, arms, hands, legs, and body---to pair with the speech. 
This section contrasts related work in two paradigms, namely cascaded and joint synthesis of co-speech gestures, and the issue of long-form synthesis with these systems.

\subsection{Speech-Driven Gesture Generation}
The main research focus in generating co-speech gestures has historically been on speech-driven methods (SDG), that generate gesture motions and 3D poses given speech audio and optionally a corresponding text-transcription input.
When deployed in human-computer interaction, inputs would be based on synthetic speech from a TTS system, defining a cascaded (a.k.a.\ pipeline) approach where speech is synthesized first and without taking gesture into account.

The SDG problem has been extensively studied; see \cite{wagner2014gesture} for an introduction and \cite{liu2021speech,nyatsanga2023comprehensive} for reviews. Recent systems \cite{yang2023diffusestylegesture,amuse,convofusion,raggesture,semanticgesticulator,holegest} have explored topics like diffusion-based models, retrieval-augmented generation, and methods for incorporating semantic and contextual information.

Despite being a popular research problem, SDG is limited by domain mismatch between speech and gesture in practical (cascaded) applications. Compared to SDG training corpora, TTS systems are trained on different datasets, with different speaker types (voice actors versus stage actors)
and different types of speech (read-aloud versus spontaneous speech). These domain mismatches are detrimental to conversational applications \cite{alexanderson2020generating,szekely2019spontaneous}.
Furthermore, SDG output may degrade when deployed, since the input speech audio from a TTS system may differ from the natural human speech seen in the training data.
For this reason, we consider TTSG to avoid the domain mismatch introduced by cascaded TTS and SDG systems.

\subsection{Joint Speech and Gesture Generation}
TTSG, the idea of synthesizing speech and gesture together from text as an alternative to SDG, was first considered in \cite{salem2010towards}, with the first neural network for the task described in \cite{wang2021integrated}.
This subsequently evolved to consider deep generative modeling
using diffusion and flow matching, including Diff-TTSG \cite{mehta2023diff}, Match-TTSG \cite{matchttsg}, MAGI \cite{mehta2024fake}, and, more recently, autoregression, like Gelina \cite{gelina} and DualTrack \cite{dualtrack}. Among these, Gelina \cite{gelina} additionally supports joint voice and gesture-style imitation from a short reference clip of speech and gesture, similar to reference-conditioned SDG methods such as PersonaGest \cite{personagest} and MECo \cite{meco}. 

Joint multimodal synthesis not only avoids running separate speech and gesture-generation systems in sequence, but also better reflects prevailing theories of human communication, which hold that speech and gesture are constructed together from a shared communicative intent \cite{mcneill1992hand}.
Like in this article, a string of words to be spoken is typically used to approximate communicative intent, although a handful of very recent works \cite{miburi,vibes,dyadit} generate output based on a deeper integration with LLMs or SpeechLLMs.

\subsection{Long-Form Synthesis}
Like in TTS, SDG and TTSG research has conventionally focused on generating and evaluating individual utterances in isolation, also assuming the entire input sequence to be known in advance. This is a poor fit for spoken interactions, where sentences follow and depend on one another, and for responsive dialog systems that generate text incrementally, like standard LLMs.
Moreover, scaling SDG and TTSG systems to long-form output often presents computational obstacles, degraded output quality, or both.

The issue of long output generation in chunked autoregression has recently received interest in 2D RGB video generation \cite{encore,mutualforcing}, with Diffusion Forcing (DF) \cite{diffusionforcing,DF2} emerging as an effective solution to the problem. Very recently, DF-based techniques have been applied to SDG systems \cite{paspa,dynacontalk}, but these systems still assume that all the speech to be uttered is known in advance.
In this paper, we thus consider the largely unexplored problem of coherent speech and gesture generation over extended durations, and how DF can solve it for TTSG. To our knowledge, Mahjong is the first framework to adopt DF in long-form TTSG.
\section{Method}
\label{sec:method}
\subsection{Framework Overview}
\label{sec:3.1}

Figure~\ref{fig:architecture} illustrates Mahjong, which comprises two jointly trained Diffusion Transformers (DiTs): a phoneme-duration DiT (Ph-DiT) and a multimodal DiT (MM-DiT). Given text and a short paired speech-gesture reference, Ph-DiT predicts phoneme durations to establish the generation timeline. MM-DiT then jointly generates speech and 3D gestures conditioned on the phonemes, the reference, and, for continuation, previously generated context. The two DiTs share a phoneme embedding table and speaker projection. Their outputs are converted into speech audio and 3D gestures.

\subsection{Joint Generation and Temporal Alignment}
\label{sec:3.2}
\textbf{Phoneme to Duration.}
Text is normalized and converted into phoneme tokens using eSpeak-ng\footnote{\url{https://github.com/espeak-ng/espeak-ng}}. A shared learnable table maps these tokens to embeddings $\mathbf{Z}_{ph}$. Each phoneme is also assigned three binary indicators: word-final, followed by punctuation, and sentence-initial. The input features $\mathbf{Z}_d$ of Ph-DiT combine projected phoneme embeddings, embeddings of these indicators, ordinal positional embeddings, and projected noisy durations in a Box-Cox-transformed space. Ph-DiT models the transformed durations through flow matching. During generation, sampled durations $\hat{d}$ are obtained by integrating the predicted velocity and applying the inverse Box-Cox transformation.

\textbf{Duration to Position.}
Given sampled durations $\{\hat d_i\}_{i=1}^{M}$ in seconds, the phoneme onsets $\tau_i$ and generation length $T$ are computed as
$\tau_i=\sum_{j<i}\hat d_j, \quad T=\left\lceil f\sum_{i=1}^{M}\hat d_i\right\rceil$,
where $f=12.5$ Hz is the frame rate of speech and gesture features.

\textbf{Joint attention and temporal alignment.}
MM-DiT maintains separate streams of speech representations $\mathbf{Z}_{sp}$ and gesture representations $\mathbf{Z}_g$.
Each block has joint self-attention, phoneme cross-attention, and a shared feed-forward network. Joint self-attention allows speech-gesture interaction; in cross-attention, modality-specific queries attend to shared phoneme keys and values. RoPE \cite{rope} encodes positions in seconds for both attention mechanisms: speech and gesture frames share frame positions, and phoneme positions are given by $\tau_i$. These positions provide a shared temporal axis for the three modalities.

\textbf{Adaptive conditioning.}
Four independent adaLN-Zero modules \cite{dit} provide adaptive modulation. In Ph-DiT, $\mathrm{AdaLN}_{d}$ uses duration flow time and speaker embedding to generate shift, scale, and gate parameters. In MM-DiT, $\mathrm{AdaLN}_{sp}$ and $\mathrm{AdaLN}_{g}$ independently modulate the speech and gesture streams with shift, scale, and gate, while $\mathrm{AdaLN}_{ph}$ applies only shift and scale to phoneme embeddings before cross-attention. The speech and phoneme modules use the same speech-side conditioning vector, incorporating speaker embedding and speech guidance parameters; the gesture module instead receives gesture guidance parameters and a learned null speaker embedding. Since the speaker embedding is extracted from speech via ReDimNet \cite{redimnet}, it directly conditions the duration and speech pathways, whereas gesture-style information is provided through the speech-and-gesture reference and cross-modal interactions.

\subsection{Three-Tier Diffusion Forcing}
\label{sec:3.3}

Following Diffusion Forcing \cite{diffusionforcing,DF2}, we use a three-tier, region-wise noise schedule to train MM-DiT. A training window contains up to three regions: a clean paired reference, preceding historical speech-gesture frames with their phoneme context, and the target frames. The reference contains no transcript. For either modality, flow matching uses
\begin{equation}
    \mathbf z_t=(1-t)\mathbf x+t\boldsymbol\epsilon,
    \qquad \boldsymbol\epsilon\sim\mathcal N(\mathbf 0,\mathbf I),
    \label{eq:flow_interpolation}
\end{equation}
with data at $t=0$ and noise at $t=1$. The reference remains clean, history uses a separately sampled noise level $t_H$, and target frames use flow time $t$. Historical noise levels are biased toward low noise during training, while allowing higher noise levels for robustness. Each region shares its noise level across frames and modalities. Reference frames use a separate local RoPE axis from the shared history-and-target timeline.

Region markers distinguish reference ($1$), history ($0.5$), and target ($0$). The clean reference is excluded from the flow-matching loss, while history and target are supervised. The clean reference supplies stable voice and gesture-style information; separately noised history carries preceding temporal context. Their complementary roles support reference-conditioned imitation and stable chunk-wise continuation.

\subsection{Training and Autoregressive Generation}
\label{sec:3.4}

\textbf{Built-in classifier-free guidance.}
Conventional classifier-free guidance (CFG) combines conditional and unconditional predictions at each sampling step. Following Improved MeanFlow \cite{imf}, we instead train MM-DiT to predict guided velocities directly, requiring only one network evaluation per generation step. In the conditional view, the model receives phonemes, the clean reference, noised history, and speaker conditioning. In the unconditional view, phonemes and the speaker embedding are replaced by learned null representations and the reference is removed; importantly, the same noised history is retained. Guidance therefore changes the influence of text, speaker, and reference information, not that of history.

For each modality $m\in\{sp,g\}$, we independently sample a guidance strength $\omega_m$, allowing the influence of conditioning information to be controlled separately for speech and gesture. Unlike conventional CFG, these strengths are provided directly to MM-DiT as conditioning inputs. We additionally sample a guidance interval $[a,b]\subseteq[0,1]$ along the flow time $t$, which determines the noise levels at which guidance is applied. Half of the training samples use the full interval $[0,1]$, while the others use randomly sampled subintervals, exposing the model to different guidance schedules. The effective guidance strength is defined as $\omega_m'=\omega_m$ when $t\in[a,b]$ and $\omega_m'=1$ otherwise.

To construct the training target, we evaluate the current MM-DiT under both conditional and unconditional views, with gradients disabled. The conditional prediction $\mathbf{v}_c^m$ uses the effective guidance strength $\omega_m'$, while the unconditional prediction $\mathbf{v}_u^m$ uses unit guidance. Both evaluations use the same noisy history and target, with the conditioning information modified according to their respective views. Following the self-distillation formulation of Improved Mean Flow \cite{imf}, these predictions are combined with the ordinary flow-matching target $\mathbf{v}^m=\boldsymbol{\epsilon}^m-\mathbf{x}^m$ to construct
\begin{equation}
    \widetilde{\mathbf v}^{m}=
    \operatorname{sg}\!\left[
      \mathbf v^{m}+
      \left(1-\frac{1}{\omega_m'}\right)
      (\mathbf v_c^{m}-\mathbf v_u^{m})
    \right],
    \label{eq:built_in_cfg}
\end{equation}
where $\operatorname{sg}$ denotes stop-gradient. When guidance is inactive ($\omega_m'=1$), the correction vanishes and the target reduces to ordinary flow matching. The guided target supervises conditional target frames, whereas historical frames and unconditional samples use the ordinary flow-matching target. This allows MM-DiT to learn guided velocity prediction during training without requiring an additional unconditional evaluation during generation.

\textbf{Training objective.}
Ph-DiT and MM-DiT are jointly optimized with a shared training objective and a single AdamW optimizer \cite{adamw}.
Following the adaptive loss weighting of Improved MeanFlow \cite{imf}, our joint training objective is
\begin{equation}
    \mathcal{L}
    = \mathbb{E}_{\mathrm{batch}}
    \left[\sum_{m\in\{sp,g\}}\mathcal{A}(\ell_m)\right]
    + 0.1\mathcal{L}_d,
    \label{eq:training_loss}
\end{equation}
where $\mathcal{A}(\ell_m)=\ell_m/\operatorname{sg}(\ell_m+0.01)$ is the adaptive loss weighting function, and $\operatorname{sg}$ denotes stop-gradient.
Here, $\ell_m$ is the per-sample flow-matching loss averaged over supervised frames of modality $m\in\{sp,g\}$, and $\mathcal{L}_d$ is the duration flow-matching loss averaged over valid phonemes. 

\begin{algorithm}[t]
\caption{Training Mahjong}
\label{alg:training}
\small
\begin{algorithmic}[1]
\REQUIRE Text, speech, and gesture training clips
\STATE Extract phonemes, real durations, and speaker embedding
\STATE Compute duration flow loss $\mathcal L_d$ with Ph-DiT
\STATE Initialize phoneme onsets from forced alignment
\IF{after warm-up and $\operatorname{Bernoulli}(0.5)=1$}
    \STATE Sample durations $\hat{\mathbf d}$ using Ph-DiT
    \STATE $r\gets\sum_i\hat d_i/\sum_i d_i$
    \IF{$2/3\leq r\leq3/2$}
        \STATE Replace onsets from the aligned first onset (stop-gradient)
    \ENDIF
\ENDIF
\STATE Sample reference/history/target and apply three-tier noise
\STATE Sample CFG view, scales, and guidance interval
\STATE Obtain detached conditional/unconditional predictions
\STATE Form targets using Eq.~\ref{eq:built_in_cfg} and history masks
\STATE Predict speech/gesture velocities with MM-DiT
\STATE Compute Eq.~\ref{eq:training_loss}; update both DiTs
\end{algorithmic}
\end{algorithm}

During generation, MM-DiT relies on phoneme onsets derived from Ph-DiT-predicted durations, which may differ from ground-truth alignments. To reduce this training-generation mismatch and improve robustness to duration prediction errors, we occasionally replace aligned phoneme onsets with sampled ones during training, as detailed in Algorithm~\ref{alg:training}, while keeping all supervision targets unchanged.

\textbf{Autoregressive generation.}
Long text is processed in successive segments. Ph-DiT predicts each segment's phoneme durations, and MM-DiT jointly generates speech and gesture with the same fixed, clean reference. Subsequent segments additionally use a short, word-aligned tail of the previous generated target, re-noised to $t_H$. This history remains at its noise level until the denoising trajectory reaches $t_H$, after which it is denoised together with the new target.

At ordinary boundaries, six text-free junction frames (0.48 s) are inserted between history and target, shifting the target's phoneme onsets and frame positions accordingly. These frames have no assigned phoneme onsets and are jointly generated with the target. Junction and target frames are retained in the output; re-denoised history is discarded, and only the new target supplies the next history. Finally, speech latents are decoded to audio using Mimi \cite{moshi} and gesture features converted to 3D motion. 

More details of the framework can be found in the supplementary material.

\begin{figure*}[t]
        \centering
        \includegraphics[width=0.8\linewidth]{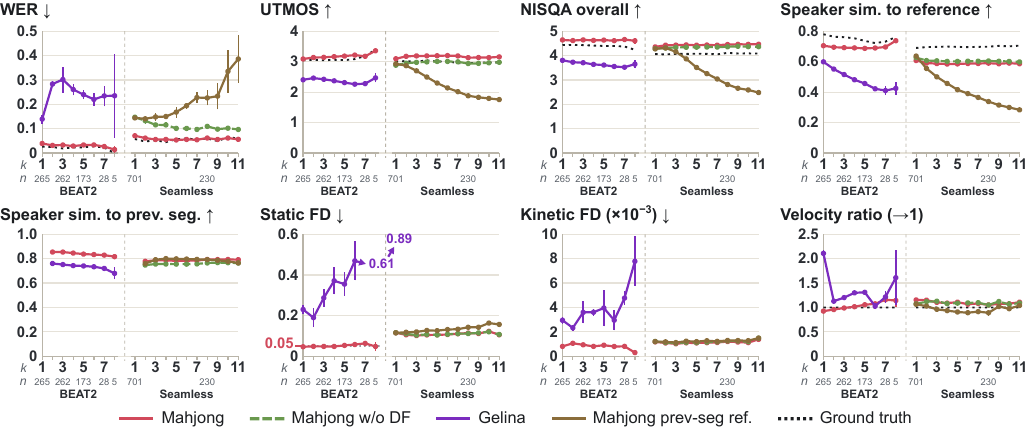}
    \caption{Per-segment speech and gesture quality during long-form generation on BEAT2 (left) and Seamless Interaction (right), with separate horizontal axes and shared vertical scales for each metric.
    Error bars indicate standard deviations across generation seeds.
    $k$ denotes the segment index and $n$ the number of evaluated sequences.
    On Seamless Interaction, 701 chains cover segments 1--7, while 230 extend to segment 11.
    }
    \label{fig:longform}
\end{figure*}
\section{Experiments}
\label{sec:experiments}

\subsection{Datasets and Preprocessing}
\label{sec:4.1} 
Recordings are divided into text-aligned clips using word-level timestamps, pauses, and clip-length constraints. Speech is represented by 512-dimensional continuous Mimi latents, while gesture is represented directly by 319-dimensional SMPL-H-based motion features \cite{smpl,smplh}. The gesture features are resampled from 30 Hz to 12.5 Hz, matching the speech latent frame rate.
Transcripts are normalized and converted into phoneme sequences. We obtain phoneme timings using Clap-IPA forced aligner \cite{clapIPA} to construct duration supervision. 
We train and evaluate Mahjong on Seamless Interaction dataset \cite{seamless} and BEAT2 dataset\cite{emage}. 
We follow the official training and test splits of both datasets. Seamless Interaction \cite{seamless} contains approximately 4,000 hours of recordings spanning different interaction settings. After applying speech and motion quality filtering, we retain 2,187.8 hours of data. 
The test set contains 139 speakers, 128 of whom are unseen in the training and validation sets, and our long-form evaluation subset contains 65 speakers, 60 of whom are unseen. 
For BEAT2 \cite{emage}, we generate the complete test recordings.


\subsection{Implementation}
\label{sec:4.2}

We first train Mahjong on Seamless Interaction \cite{seamless} and then fine-tune it on both Seamless Interaction \cite{seamless} and BEAT2 \cite{emage}.
We consider two reference selection protocols: (i) a segment from another recording of the same speaker (\textit{other-ref.}), and (ii) the initial segment of the target recording, from which the model continues generating the remaining segments (\textit{conti.}).
We employ Euler integration with 16 steps for the phoneme-duration DiT and 32 steps for the multimodal DiT, using separate CFG scales of 6 for speech and 2 for gesture. The speech CFG scale is selected based on validation performance.
Unless otherwise stated, we use these generation settings throughout the evaluations.

\subsection{Evaluation Setup}
\label{sec:4.3}
We evaluate Mahjong along four complementary aspects:
\begin{itemize}
    \item \textbf{Long-form generation stability.} Whether per-segment speech and gesture quality drops during chunk-wise autoregressive generation.
    \item \textbf{Whole-recording generation quality.} The overall quality of jointly generated speech and gestures, including their cross-modal coordination, compared with existing methods.
    \item \textbf{Segment-boundary continuity.} Whether transitions between generated segments exhibit natural speech behavior and smooth gesture motion.
    \item \textbf{Reference-conditioned imitation.} Whether the generated speech preserves the reference voice and the gestures reflect the reference motion style.
\end{itemize}

\textbf{Evaluation metrics.}
Speech quality is assessed using ASR word error rate (WER), UTMOS \cite{utmos}, and NISQA \cite{nisqa}. Gesture quality is assessed by static and kinetic Fr\'echet Distance (FD) \cite{dyadit,fd1}, geometric Fr\'echet Inception Distance ($\mathrm{FID}_g$) \cite{geoFD},
Fr\'echet Gesture Distance (FGD) \cite{fgd}, and joint velocity ratio (VR). VR compares the mean speeds of generated and ground-truth segments using the L2 norm of 52-joint frame-to-frame displacements from fixed-root forward kinematics, reported as the median across segments (ideal: 1). Speech-gesture coordination is evaluated using Beat Alignment (BA) \cite{BeatAlign,BA} and Semantic Relevance Gesture Recall (SRGR) \cite{BEAT1}. Segment-boundary continuity is assessed using speech energy, peak jerk (PJ) \cite{flowmdm}. For reference-conditioned imitation, speaker similarity (SpkSim) is measured using WavLM-large and ECAPA-TDNN \cite{wavlm,ecapa}, and gesture-style similarity is measured using style feature distance (SFD) adapted from \cite{personagesture}.

\textbf{Compared methods and protocols.}
We compare Mahjong with speech-driven gesture generation (SDG) methods \cite{amuse,convofusion,yang2023diffusestylegesture,holegest,raggesture,semanticgesticulator,seamless,paspa,dynacontalk} and text-conditioned joint speech-and-gesture generation (TTSG) methods \cite{gelina,dualtrack}. For benchmark comparisons, we follow the GENEA objective and subjective evaluation protocols \cite{genea}, thus only using \textit{conti.} for the GENEA subjective evaluation. We conduct human evaluations of gesture-style imitation. Published results obtained under different evaluation protocols are reported separately and are not directly comparable. As the compared systems differ in training data and conditioning inputs, these comparisons assess overall generation quality rather than isolating architectural contributions.

For internal comparisons, we use two separately trained models. \textit{w/o DF} retains a fixed clean reference and clean historical context ($t_H=0$), with historical frames excluded from the training loss. \textit{prev-seg ref.} is trained without a separate history region and replaces the reference with the preceding generated segment during generation.

More experiments and details are provided in the supplementary material.

\section{Experimental Results}
\label{sec:results} 

\subsection{Long-Form Generation Stability}
\label{sec:5.1}
Figure~\ref{fig:longform} presents per-segment evaluations on BEAT2 \cite{emage} and Seamless Interaction \cite{seamless}.
On BEAT2, we compare Mahjong with Gelina \cite{gelina} under the same \textit{conti.} setting and transcript-based segmentation.
On Seamless Interaction, we evaluate sequences spanning 36--145 seconds, with 701 generation chains covering the seven segments, of which 230 extend to eleven segments. Since fewer BEAT2 recordings contain later segments, the corresponding estimates are subject to greater uncertainty.

\textbf{Speech stability.}
Mahjong maintains low WER and stable UTMOS and NISQA scores across successive segments on both datasets.
Speaker similarity to the reference remains stable, while similarity between adjacent generated segments stays high, indicating limited voice identity drift.
On BEAT2, Gelina exhibits higher WER, lower speech quality scores, and decreasing speaker similarity.

\textbf{Gesture stability.}
Mahjong maintains stable static and kinetic FD across successive segments on both datasets, with velocity ratios remaining close to 1.
On BEAT2, Gelina exhibits substantially higher FD, particularly at later segments, although fewer recordings contribute to these estimates.

\textbf{Internal comparisons.}
On Seamless Interaction, \textit{w/o DF} achieves comparable gesture quality and speaker similarity to the reference, but exhibits higher WER and lower UTMOS and NISQA scores, indicating that the performance gap is more pronounced for speech than for gesture generation.
\textit{Prev-seg ref.} shows progressive degradation in speech quality, speaker similarity to the original reference, and static FD. Notably, its similarity between adjacent generated segments remains high despite substantial drift from the original reference, suggesting that local voice consistency does not ensure long-term speaker identity preservation.
These observations suggest that the fixed clean reference helps anchor speaker identity, while historical context supports continuation.
Since the internal models differ in training and generation configurations, these comparisons do not isolate the contribution of historical noise scheduling alone.

\begin{table}[t]
\centering
\caption{
Speech generation quality on BEAT2.  
}
\label{tab:speech_comparison}
\small
\setlength{\tabcolsep}{1pt}
\begin{tabular}{lcccc}
\toprule
\textbf{Method}
& \textbf{WER} $\downarrow$
& \textbf{UTMOS} $\uparrow$
& \textbf{NISQA} $\uparrow$
& \textbf{SpkSim} $\uparrow$ \\
\midrule
Ground truth
& 2.45 & 3.051 & 4.411 & 0.720 \\
\midrule
Mahjong (other-ref.)
& \textbf{3.07} & \textbf{3.155}
& \textbf{4.637} & 0.692 \\
Mahjong (conti.)
& 3.35 & 3.148
& 4.632 & \textbf{0.695} \\
\bottomrule
\end{tabular}
\end{table}

\begin{table}[t]
\centering
\caption{
Gesture evaluation on BEAT2. Following the GENEA protocol \cite{genea}, the objective metrics are computed on the whole recordings. 
$^\dagger$ indicates the TTSG systems and the others are SDG systems.
Gray rows show published results under different evaluation protocols; they are provided for reference and are not strictly comparable with the other rows.
}
\label{tab:genea_comparison}
\small
\setlength{\tabcolsep}{3pt}
\begin{tabular}{lcccc}
\toprule
\textbf{Models}
& \textbf{FGD} $\downarrow$
& \textbf{BA} $\rightarrow$
& \textbf{SRGR} $\uparrow$
& $\mathbf{FID_g}$ $\downarrow$ \\
\midrule
Motion capture
& 0.000 & 0.645 & 1.000 & -- \\
\midrule
AMUSE \cite{amuse}
& 0.785 & 0.757 & 0.394 & 0.997 \\
ConvoFusion \cite{convofusion}
& 0.600 & 0.611 & 0.448 & 0.817 \\
DiffuseStyleGesture \cite{yang2023diffusestylegesture}
& 7.110 & 0.608 & 0.312 & 10.130 \\
HoloGest \cite{holegest}
& 0.625 & 0.539 & 0.469 & 0.972 \\
RAG-Gesture \cite{raggesture}
& 0.515 & 0.648 & 0.427 & 0.660 \\
Seamless \cite{seamless}
& 4.743 & 0.626 & 0.348 & 7.397 \\
SemanticGesticulator \cite{semanticgesticulator}
& 0.473 & 0.681 & 0.398 & 0.749 \\
\midrule
Gelina (conti.)$^\dagger$ \cite{gelina}
& 2.833 & 0.674 & 0.488 & 4.595 \\
\textbf{Mahjong (other-ref.)$^\dagger$}
& 0.211
& 0.642
& 0.465
& 0.376 \\
\textbf{Mahjong (conti.)$^\dagger$}
& \textbf{0.138}
& 0.646
& \textbf{0.579}
& \textbf{0.239} \\
\midrule
\rowcolor{gray!12}
PASPA \cite{paspa}
& 0.233 & 0.645 & -- & -- \\
\rowcolor{gray!12}
DynaConTalk \cite{dynacontalk}
& 0.175 & 0.536 & -- & -- \\
\rowcolor{gray!12}
DualTrack$^\dagger$ \cite{dualtrack}
& 6.889 & 0.567 & -- & -- \\
\bottomrule
\end{tabular}
\end{table}

\begin{table}[t]
\centering
\caption{
Subjective evaluation on BEAT2, following the GENEA protocol \cite{genea}.
Motion realism is reported as Elo scores \cite{elo}, jointly fitted with the official GENEA votes.
SGA: speech-gesture alignment, measured by the weighted preference rate (WPR) for correctly matched speech-gesture pairs.
Brackets indicate 95\% confidence intervals (CI). A WPR of 0.5 corresponds to chance level.
}
\label{tab:human_evaluation}
\small
\setlength{\tabcolsep}{3pt}
\begin{tabular}{lcc}
\toprule
\textbf{Models}
& \textbf{Realism (Elo $\uparrow$)}
& \textbf{SGA (WPR $\uparrow$)} \\
\midrule
Motion capture
& 1103 [1082, 1124]
& 0.739 [0.712, 0.765] \\
Seamless
& \textbf{1096 [1074, 1118]}
& \textbf{0.751 [0.714, 0.787]} \\
\textbf{Mahjong (conti.)}
& 1075 [1032, 1120]
& 0.610 [0.564, 0.655] \\
ConvoFusion
& 1067 [1050, 1085]
& 0.495 [0.468, 0.522] \\
RAG-Gesture
& 1049 [1030, 1068]
& 0.491 [0.462, 0.521] \\
SemanticGesticulator
& 1039 [1020, 1058]
& 0.573 [0.545, 0.600] \\
HoloGest
& 1046 [1028, 1065]
& 0.600 [0.573, 0.626] \\
AMUSE
& 802 [766, 836]
& 0.518 [0.488, 0.546] \\
DiffuseStyleGesture
& 667 [622, 707]
& 0.609 [0.581, 0.637] \\
\bottomrule
\end{tabular}
\end{table}

\subsection{Whole-Recording Generation Quality}
\label{sec:5.2}

\textbf{Speech generation.}
Table~\ref{tab:speech_comparison} summarizes speech quality across all generated segments of complete BEAT2 recordings, averaged over five generation seeds. WER is computed at the corpus level, while UTMOS, NISQA, and SpkSim are averaged across segments.
Mahjong achieves low WER close to ground truth, with UTMOS and NISQA scores comparable to or higher than those of real speech. Both reference-selection protocols yield similar speech quality scores and speaker similarity, indicating relatively consistent performance across reference conditions.
Comparative per-segment results against Gelina are presented in Fig.~\ref{fig:longform}.

\textbf{Gesture generation and coordination.}
Table~\ref{tab:genea_comparison} shows that Mahjong achieves the lowest FGD and $\mathrm{FID}_g$, and the highest SRGR under the \textit{conti.} setting among systems evaluated using the same GENEA protocol, while maintaining Beat Alignment close to motion capture.
The \textit{other-ref.} setting also achieves competitive gesture quality, although its FGD and SRGR are less favorable than the \textit{conti.} setting.
Published results from PASPA \cite{paspa}, DynaConTalk \cite{dynacontalk}, and DualTrack \cite{dualtrack} are included for reference under their respective evaluation protocols.
Notably, Mahjong generates both speech and gestures from text, whereas SDG systems are conditioned on ground-truth speech.

We further evaluate motion realism and speech-gesture alignment (SGA) through subjective studies following the GENEA protocol \cite{genea}.
Both use five-level pairwise judgments. For realism, participants compare gesture naturalness, and their votes are combined with official GENEA votes to compute Elo scores \cite{elo}.
For SGA, participants compare correctly matched speech-gesture pairs with mismatched pairs from the same speakers.
We collected 411 realism judgments from 14 raters and 678 SGA judgments from 34 raters.

As shown in Table~\ref{tab:human_evaluation}, Mahjong achieves competitive perceived motion realism, with an Elo confidence interval overlapping that of Seamless.
Its SGA weighted preference rate of 0.610 (95\% CI: [0.564, 0.655]) exceeds the chance level of 0.5, indicating perceptible correspondence between generated speech and gestures.
Although below motion capture and Seamless in SGA, Mahjong achieves performance comparable to several evaluated SDG systems despite generating both modalities from text.

\begin{figure}[t]
    \centering
    \includegraphics[width=0.8\columnwidth]{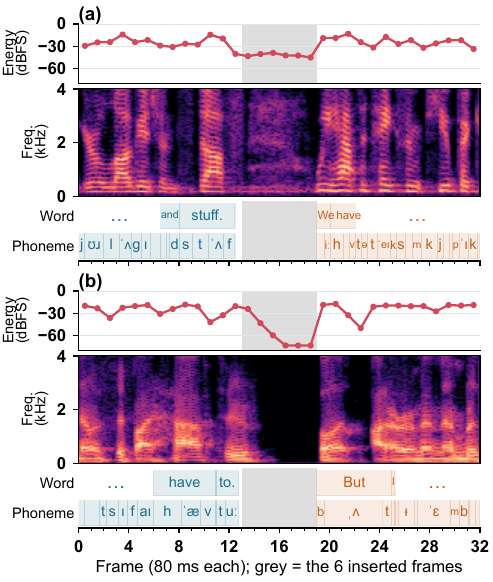}
    \caption{Examples of generated speech junctions on Seamless Interaction: (a) an audible inhalation-like sound between ``stuff'' and ``We''. (b) a predominantly silent pause between ``to'' and ``But''.
    }
    \label{fig:boundary_spectrograms}
\end{figure}

\subsection{Segment-Boundary Continuity}
\label{sec:5.3}
\textbf{Speech continuity.}
We measure the frame-wise root-mean-square (RMS) speech level in dBFS around generated segment boundaries. Across the six text-free junction frames, the median levels are $-54.1$ dBFS on Seamless Interaction and $-59.2$ dBFS on BEAT2, compared with approximately $-20$ to $-25$ dBFS in the adjacent speech regions. The central junction frames typically reach around $-60$ dBFS, indicating predominantly near-silent pauses.
Nevertheless, the junctions are not always silent. As illustrated in Fig.~\ref{fig:boundary_spectrograms}, sample (a) contains an inhalation-like sound between the word-final fricative ``/f/'' in ``stuff'' and the approximant ``/w/'' in ``We''.
In sample (b), the final vowel ``/u:/'' in ``to'' fades into silence, with the last junction frames remaining effectively silent before the bilabial stop ``/b/'' in ``But''.
These examples suggest that Mahjong generates plausible, context-dependent acoustic transitions without explicit phoneme onsets assigned to junction frames.

\textbf{Gesture continuity.}
Table~\ref{tab:boundary_motion} reports peak jerk (PJ) around segment boundaries and within segments on BEAT2.
Retaining the six generated junction frames substantially reduces boundary PJ compared with directly concatenating adjacent segments.
Although boundary PJ remains higher than in ground-truth motion, the results demonstrate that the generated junction frames help mitigate abrupt motion transitions without post-generation smoothing or interpolation.
Additional acoustic examples and subjective evaluations of segment-boundary continuity are provided in the supplementary material.


\begin{table}[t]
\centering
\caption{
Peak jerk (PJ) on BEAT2 using 43 joints, following \cite{flowmdm}. Values are reported as \textit{other-ref. / conti.}
Boundary and Mid denote boundary-centered and within-segment windows.
}
\label{tab:boundary_motion}
\small
\setlength{\tabcolsep}{5pt}
\begin{tabular}{lcc}
\toprule
\textbf{Setting}
& \textbf{Boundary} $\downarrow$
& \textbf{Mid} $\downarrow$ \\
\midrule
Mahjong
& \textbf{0.127/0.126}
& 0.056/0.057 \\
Mahjong w/o junction
& 0.512/0.507
& 0.056/0.057 \\
\midrule
Ground truth
& 0.05947
& 0.05949 \\
\bottomrule
\end{tabular}
\end{table}

\subsection{Reference-Conditioned Imitation}
\label{sec:5.4}

Voice imitation is evaluated through speaker similarity in Secs.~5.1 and 5.2. Here, we focus on gesture-style imitation from approximately five seconds of paired speech-gesture reference, without speaker-specific fine-tuning.

We conduct a subjective evaluation on BEAT2 and Seamless Interaction. Participants view a five-second silent gesture reference and two candidate clips rendered using the same animated character: one generated by Mahjong and the other motion capture from a different segment of the same speaker. They judge which candidate more closely resembles the reference gestures using a five-level pairwise preference scale. We compute weighted preference rates (WPRs) following the GENEA protocol \cite{genea}.

Across 17 raters and 340 judgments, Mahjong achieves an overall WPR of 0.728 (95\% CI: [0.687, 0.767]). The WPR is 0.714 (95\% CI: [0.644, 0.777]) on BEAT2 and 0.745 (95\% CI: [0.704, 0.786]) on Seamless Interaction, where all evaluated speakers are unseen during training. These results demonstrate effective reference-conditioned gesture imitation, including for unseen speakers.

We further evaluate gesture imitation using a reference-relative Style Feature Distance (SFD), adapted from \cite{personagesture}, where lower scores indicate greater similarity in motion characteristics. On Seamless Interaction, where most evaluated speakers are unseen during training, Mahjong achieves an SFD of 3.727, compared with 4.614 for the model trained without gesture-reference conditioning. Evaluating the same generated gestures against references from different speakers increases SFD to 5.114. These results provide complementary objective evidence of reference-conditioned gesture imitation.

\section{Conclusion}
\label{sec:conclusion}
We presented Mahjong, a framework for long-form joint speech and 3D gesture generation from text. By combining phoneme-duration modeling, temporally aligned multimodal attention, and three-tier Diffusion Forcing, Mahjong enables chunk-wise autoregressive generation of both modalities. A short paired reference further enables voice and gesture-style imitation. 
Extensive evaluations show improved long-form speech and gesture quality over Gelina \cite{gelina}, substantially better reported gesture metrics than DualTrack \cite{dualtrack}, and competitive gesture quality compared with SDG systems despite generating both modalities directly from text.
Long-form evaluations show stable generation quality across successive segments, while generated junction frames mitigate motion discontinuities and produce context-dependent acoustic transitions. These results highlight the potential of jointly modeling speech and gestures for coherent, long-form, and personalized multimodal generation.

\section{LLM Usage Statement}
ChatGPT was used to assist with language editing, and structural refinement. Claude Code was used to assist with coding. The authors reviewed and revised the AI-assisted content and take full responsibility for the accuracy, originality, and scientific validity of the submitted work.
{
    \small
    \bibliographystyle{ieeenat_fullname}
    \bibliography{main}
}

\clearpage
\setcounter{page}{1}
\maketitlesupplementary

\section{Datasets and Preprocessing}
\label{sec:supp_data}
\subsection{Datasets}
We train Mahjong using three subsets: Seamless Interaction \textit{improvised}, Seamless Interaction \textit{naturalistic} \cite{seamless}, and BEAT2 English \cite{emage}. All three are processed into a common representation consisting of paired speech and gesture sequences, phoneme annotations, phoneme durations, and speaker embeddings.

\paragraph{Seamless Interaction.}
We use the \textit{improvised} and \textit{naturalistic} subsets of Seamless Interaction \cite{seamless}. The former contains interactions performed under specified scenarios, while the latter contains natural conversations. Both subsets include four interaction categories: \texttt{ipc\_conversation}, \texttt{collaborative\_storytelling}, \texttt{charades}, and \texttt{grounded\_gesture}. We retain the first two categories, as they are more relevant to our task of joint speech-and-gesture generation.

Each recording provides speech, word-level transcripts with timestamps, and video-reconstructed SMPL-H motion at 30 Hz. To reduce storage requirements, we convert the original 48-kHz, 32-bit floating-point audio to 24-kHz, 16-bit PCM during download. We use the provided transcripts and word timings rather than performing speech recognition again. The test set contains 139 speakers, of whom 128 are unseen in the training and validation sets. Our long-form evaluation subset contains 65 speakers, including 60 unseen speakers.

\paragraph{BEAT2.}
We use the English portion of BEAT2 \cite{emage}, following its dataset split of 1,093 training, 106 validation, and 265 test recordings. Each recording contains 16-kHz speech, SMPL-X motion at 30 Hz, and TextGrid annotations.

We convert BEAT2 into the same input format as Seamless Interaction. Audio is resampled to 24 kHz and stored as 16-bit PCM, while SMPL-X motion is converted to SMPL-H by retaining the body joints, adjusting the hand rotations using the SMPL-X hand mean pose, and discarding the jaw and eye joints. 
Instead of using the provided TextGrid transcripts, we transcribe all BEAT2 recordings with Whisper-large-v3 to obtain word timestamps and punctuation \cite{whisper}. This provides a consistent basis for sentence segmentation and subsequent phoneme alignment, especially some textgrid transcripts from BEAT2 cannot match the audio (e.g., 2\_scott\_0\_67\_67) or empty transcript (e.g., 3\_solomon\_0\_25\_25). 

\subsection{Preprocessing}
\label{subsec:preprocessing}
\paragraph{Segmentation.}
For both datasets, we segment recordings based on word-level timestamps. We first discard words with missing timestamps or single-word durations exceeding 3 seconds. Each transcript sentence is then split at inter-word pauses longer than 1.5 seconds. Units exceeding 15 seconds are further divided at word boundaries.

We then group consecutive units into segments, targeting approximately 10 seconds. A segment is finalized when its duration reaches 10 seconds, when the gap before the next unit exceeds 1.5 seconds, or when adding the next unit would exceed 15 seconds. We keep only segments between 4 and 15 seconds, with boundaries defined by the onset of the first word and the offset of the last word.

\paragraph{Seamless Interaction quality filtering.}
We apply the same segment-level quality filtering to the \textit{improvised} and \textit{naturalistic} subsets. A segment is excluded if any of the following conditions apply:
\begin{itemize}
    \item Fewer than 25\% of motion frames are free of quality warnings.
    \item Word coverage, defined as the total word duration divided by segment duration, is below 50\%.
    \item Motion energy, measured as the mean squared difference between consecutive valid rotation frames, is below $3\times10^{-4}$.
    \item Mean word confidence is below 0.4, or more than 30\% of words have confidence below 0.5.
    \item The segment contains fewer than eight words, or its speaking rate is outside 2-8 words per second.
    \item The maximum absolute root translational velocity is at least 0.999, indicating possible clipping or abrupt displacement.
\end{itemize}
Quality-warning frames include those marked as invalid by the dataset, frames with excessive joint angular velocity (above $12\,\mathrm{rad/s}$, including adjacent frames), and frames with excessive wrist twist (above $120^\circ$).
Motion energy is computed from the 312 joint-rotation channels of the 12.5-Hz gesture representation. We first calculate the frame-to-frame differences for each rotation channel. We then retain only pairs of consecutive frames where both frames are free of quality warnings.
Finally, we square the differences and compute their mean across all retained frame pairs and rotation channels. 
Low motion energy indicates nearly static joint rotations.
The speaking rate is computed as the word count divided by the total duration covered by words. These criteria exclude 21.95\% and 28.14\% training segments from the \textit{improvised} and \textit{naturalistic} subsets, respectively.

\textbf{Speaker overlap filtering.}
Some participants appear in both the \textit{improvised} and \textit{naturalistic} subsets, and the official splits do not guarantee speaker separation across subsets. To reduce speaker overlap between the combined training and validation sets, we remove from the \textit{naturalistic} training split all segments belonging to speakers who appear in the \textit{improvised} validation split. Similarly, we remove from the \textit{naturalistic} validation split all segments belonging to speakers who appear in the \textit{improvised} training split. Speaker identities are matched using the acquisition source and participant ID, ignoring trailing letter suffixes.

After accounting for segments already excluded by quality filtering, this removes an additional training and validation segments (around 2,500) from the \textit{naturalistic} subset. The \textit{improvised} splits remain unchanged. 

\paragraph{BEAT2 quality filtering.}
BEAT2 uses a separate set of segment-level filtering criteria. We exclude segments with more than 10\% of frames exhibiting excessive angular velocity (above $12\,\mathrm{rad/s}$) or wrist twist (above $120^\circ$), motion energy below $3\times10^{-4}$, word coverage below 25\%, fewer than eight words, or speaking rate outside 2-8 words per second.

At the recording level, we assess transcript reliability by comparing the original TextGrid transcripts with Whisper-large-v3 transcriptions.
After manual inspection, we exclude recordings with a word error rate (WER) above 15\% from the training and validation splits.
We also notice that some recordings with extremely high WER (above 99\%) contained high-quality speech but had missing or incorrect TextGrid transcripts.
We kept seven such recordings after verifying that the discrepancies originated from transcript errors rather than poor speech quality.
Overall, the combined filtering criteria remove 21.31\% of training segments and 18.43\% of validation segments.

No quality filtering is applied to the BEAT2 test split, preserving all 265 recordings for evaluation.


\paragraph{Retained data.}
Table~\ref{tab:supp_data_stats} summarizes the amount of data after quality filtering and (only applicable in Seamless Interaction) speaker overlap filtering. 
In all splits, the Seamless Interaction data includes 2,132.8 hours for training, 28.6 hours for validation, and 26.37 hours for testing (totally 2,187.8 hours).

\begin{table}[t]
\centering
\caption{Data retained after preprocessing and filtering.}
\label{tab:supp_data_stats}
\small
\begin{tabular}{@{}llrr@{}}
\toprule
Dataset & Split & Segments & Hours \\
\midrule
Seamless \textit{improvised} & Train & 326,471 & 834.2 \\
                            & Val.  & 4,278   & 11.4  \\
                            & Test & 3,226 & 8.58\\
Seamless \textit{naturalistic} & Train & 473,307 & 1,298.6 \\
                              & Val.  & 6,399  & 17.2  \\
                              & Test & 6,766 & 17.79\\
BEAT2 & Train & 4,694 & 14.51 \\
      & Val.  & 540   & 1.65  \\
      & Test & 1,589 & 4.88\\
\bottomrule
\end{tabular}
\end{table}

\subsection{Speech and Gesture Representations}

\paragraph{Speech representations.}
All audio is processed at 24 kHz. We normalize each segment to an integrated loudness of $-23$ LUFS, limiting the gain to 40 dB and the output peak to $-2$ dBFS.

We encode speech using the pretrained Mimi codec, which operates at 12.5 Hz with 32 residual vector-quantization codebooks. The discrete codes are decoded through the quantizer to reconstruct 512-dimensional continuous speech latents, which serve as the speech representation for training and generation.

We also extract a 192-dimensional speaker embedding using pretrained ReDimNet-M. The encoder processes the first three seconds of the loudness-normalized audio, resampled to 16 kHz, and its output is L2-normalized.

\paragraph{Gesture representations.}
We represent gesture motion using SMPL-H joint rotations in 6D form. The representation contains 52 joints, comprising 13 upper-body joints, 30 hand joints, and 9 lower-body joints. Together with three root translational velocity components and four foot-contact indicators, each frame contains $D_g = 52 \times 6 + 3 + 4 = 319$
 features.

We resample the original 30-Hz motion to 12.5 Hz by linear interpolation, matching the speech latent frame rate. No temporal smoothing or learned motion codec is applied. The depth component of root translational velocity is set to zero after normalization.

\paragraph{Frame-level motion quality indicators.}
Even after segment-level filtering, retained samples may contain individual motion frames with reconstruction errors or implausible movements. Rather than removing these frames, we introduce three binary quality indicators (thereafter, region indicators): invalid body reconstruction, excessive joint angular velocity (above $12\,\mathrm{rad/s}$, including adjacent frames), and excessive wrist twist (above $120^\circ$).

These indicators are provided as additional conditioning inputs to MM-DiT, while all frames in retained segments contribute to the training loss. This allows the model to distinguish potentially undesirable motion patterns from clean motion during training. During generation, all three indicators are set to zero to encourage Mahjong generating the gesture frames without these artifacts.

\subsection{Phoneme and Duration Annotations}
\paragraph{Text normalization and phonimizer.}
Both datasets follow the same phoneme-processing pipeline.

We follow the phoneme preprocessing of Voxtreams \cite{voxtream,voxtream2}, preceded by our own rule-based text corrections for written forms that the normalizer misreads (ordinals, decades and number plurals, long digit strings, and interjections such as ``mm-hmm'', which are rewritten to ``hmm''). The corrected text is passed through the English normalizer of Voxtream \cite{voxtream}. The normalized text is divided at punctuation boundaries and converted to IPA phonemes using eSpeak-NG\footnote{\url{https://github.com/espeak-ng/espeak-ng}} (v1.52.0, American English). The phonemes are mapped to the 123-entry VoXtream vocabulary, which includes an unknown token for out-of-vocabulary symbols; an additional padding entry gives a total vocabulary size of 124.
Punctuation marks are removed from the phoneme sequence. We also identify a predefined set of 25 filler words, such as ``uh'', ``um'', and ``uh-huh'', and remove their phonemes when their positions can be identified reliably.

\paragraph{Phoneme alignment.}
We fully follow Voxtream2 \cite{voxtream2} to align the phoneme. 
We first obtain phoneme onset times using a word-anchored alignment procedure based on ClapIPA \cite{clapIPA}, with the word-level timestamps of the transcript as anchors. 
Within each punctuation-delimited text span, we first attempt to match each word to a corresponding phoneme group. When a one-to-one correspondence cannot be established, we allow multiple phoneme groups to be associated with a single word. If matching still fails, we merge the entire span into a single alignment unit, or, as a last resort, treat the entire segment as one unit.
The resulting alignment units are grouped into audio chunks of at most 5 seconds. If an individual unit exceeds 5 seconds, it forms its own chunk. At most 0.1 seconds of silence is retained between consecutive units within a chunk. ClapIPA then aligns the phonemes to 16-kHz audio at a temporal resolution of 20 ms, using a monotonic alignment between speech frames and phoneme representations.
The predicted phoneme onsets are mapped back to the original recording timeline using the transcript start time of their corresponding alignment unit. This limits the accumulation of alignment errors across units. 
We then convert the onsets to segment-relative times and clamp any out-of-range values to the segment boundaries. When multiple phoneme onsets fall within the same 20-ms frame, we distribute them evenly within that frame to obtain strictly increasing onset times. 
Segments for which this adjustment fails are retained without valid phoneme alignment.  
After data filtering, all phonemes are successfully aligned in 99.97\% of Seamless Interaction segments and 100\% of BEAT2 segments.

\paragraph{Phoneme durations.}
Inspired by Voxtream \cite{voxtream}, we compute each phoneme duration from the difference between consecutive onset times. The first phoneme begins at the segment start, and the final phoneme ends at the segment boundary. Inter-word pauses are incorporated into the duration of the preceding word's final phoneme rather than represented as separate silence intervals. Consequently, phoneme durations represent onset-to-onset intervals, which may include both phoneme articulation and subsequent silence.
Segments with unsuccessful phoneme alignment are not excluded from training. Instead, they use an unknown phoneme as the text condition and do not contribute to the duration loss. 

Each phoneme is represented by a token ID, an onset time, and a duration, together with three binary indicators specifying whether it is word-final, followed by punctuation, or sentence-initial. 
Ph-DiT supports sequences of up to 384 phonemes using learned ordinal positional embeddings. This is the model's maximum supported phoneme sequence length, distinct from the 124-entry phoneme vocabulary.

\subsection{Feature normalization.}
Phoneme, speech and gesture features are normalized independently by subtracting the per-dimension mean and dividing by the corresponding standard deviation. 

\section{Implementation and Training Details}
\subsection{Model Architecture}
Mahjong comprises two jointly trained Diffusion Transformers: a phoneme-duration DiT (Ph-DiT) and a multimodal DiT (MM-DiT). Both employ flow matching and share a learnable phoneme embedding table and speaker projection. Table~\ref{tab:supp_architecture} summarizes their architectural configurations. Together, the two DiTs contain approximately 306.5 million parameters, excluding pretrained encoders and decoders.

\begin{table}[t]
\centering
\caption{Architecture configurations and parameter counts of Mahjong. The MM-DiT parameter count includes 244,224 conditioning parameters shared with Ph-DiT. Shared parameters are counted in MM-DiT.}
\label{tab:supp_architecture}
\small
\begin{tabular}{lcc}
\toprule
Configuration & MM-DiT & Ph-DiT \\
\midrule
Parameters & 303,390,783 & 3,153,408 \\
Transformer blocks & 12 & 2 \\
Hidden dim & 768 & 256 \\
Attention heads & 12 & 4 \\
Head dim & 64 & 64 \\
SwiGLU hidden dim & 2048 & 704 \\
Positional encoding & Temporal RoPE & Learned ordinal \\
\bottomrule
\end{tabular}
\end{table}

\paragraph{Phoneme-duration DiT.}
Ph-DiT consists of two Transformer blocks with a hidden dimension of 256, four attention heads, and a SwiGLU feed-forward hidden dimension of 704. It operates along the phoneme sequence, using learned ordinal positional embeddings for sequences of up to 384 phonemes. It predicts phoneme durations through flow matching, conditioned on phoneme embeddings, phoneme-level indicators, and a speaker embedding.

\paragraph{Multimodal DiT.}
MM-DiT contains 12 dual-stream Transformer blocks with a hidden dimension of 768 and 12 attention heads. Speech and gesture are represented by separate residual streams, each projected into the shared hidden dimension. MM-DiT contains 303.39 million parameters, while Ph-DiT contains 3.15 million, giving Mahjong approximately 306.5 million parameters in total.

Each MM-DiT block performs joint self-attention, phoneme cross-attention, and feed-forward processing. Table~\ref{tab:supp_attention} summarizes the attention interactions among the three modalities. In joint self-attention, speech and gesture interact bidirectionally, whereas in phoneme cross-attention, both modalities attend to shared phoneme representations. Phoneme embeddings are computed once per forward pass and provided to all Transformer blocks, each with its own cross-attention projections. Temporal RoPE is applied to both attention mechanisms, using a shared temporal axis for speech, gesture, and phoneme positions. The clean reference uses a separate local positional axis.

\begin{table}[t]
\centering
\caption{Query--Key/Value interactions within each MM-DiT block. ``JA'' denotes joint-attention blocks, while ``CA'' denotes phoneme cross-attention blocks. ``SA'' denotes self-attention blocks}
\label{tab:supp_attention}
\small
\begin{tabular}{@{}lccc@{}}
\toprule
$Q$ / $KV$ & Speech & Gesture & Phoneme \\
\midrule
Speech  & JA & JA & CA \\
Gesture & JA & JA & CA \\
Phoneme & --    & --    & (SA in Ph-DiT) \\
\bottomrule
\end{tabular}
\end{table}

\begin{table*}[t]
\centering
\caption{Input representations and conditioning information used in Mahjong. Dimensions refer to features before projection unless otherwise specified.}
\label{tab:supp_inputs}
\small
\begin{tabular}{@{}llcl@{}}
\toprule
Component & Input feature & Dimension & Description \\
\midrule
\multicolumn{4}{@{}l}{\textbf{MM-DiT: Speech stream}} \\
& Mimi continuous latent & 512 & Reconstructed from quantized codes \\
& Region indicator & 1 & Reference, history, or target \\
& \textbf{Total speech input} & \textbf{513} & Projected to 768 \\
\midrule
\multicolumn{4}{@{}l}{\textbf{MM-DiT: Gesture stream}} \\
& Upper-body joint rotations & $13\times6=78$ & Torso and arm joints \\
& Hand joint rotations & $30\times6=180$ & Finger joints of both hands \\
& Lower-body joint rotations & $9\times6=54$ & Lower-body joints \\
& Root translational velocity & 3 & 3D root velocity \\
& Foot-contact indicators & 4 & Contact states \\
& \textit{Gesture motion features} & \textit{319} & Direct SMPL-H-based representation \\
& Region indicator & 1 & Reference, history, or target \\
& Frame-quality indicators & 3 & Motion-quality flags \\
& Unconditional-view indicator & 1 & Conditional or unconditional view \\
& \textbf{Total gesture input} & \textbf{324} & Projected to 768 \\
\midrule
\multicolumn{4}{@{}l}{\textbf{Shared and MM-DiT conditioning}} \\
& Phoneme embeddings & 768 & Shared embedding table; cross-attention \\
& Phoneme onset positions & 1 & Time in seconds; temporal RoPE \\
& Speaker embedding & 192 & Pretrained ReDimNet-M; projected conditioning \\
& Speech guidance strength & 1 & Speech-side adaLN conditioning \\
& Gesture guidance strength & 1 & Gesture-side adaLN conditioning \\
& Guidance interval & 2 & Start and end of active guidance \\
& Flow-matching time & 1 & Noise level for MM-DiT \\
\midrule
\multicolumn{4}{@{}l}{\textbf{Ph-DiT-specific inputs}} \\
& Phoneme-level indicators & 3 & Word-final, punctuation, sentence-initial \\
& Ordinal position & 1 & Learned positional embedding \\
& Noisy transformed duration & 1 & Scalar duration flow state per phoneme \\
& Duration flow time & 1 & Flow-matching time for Ph-DiT \\
\bottomrule
\end{tabular}
\end{table*}

\paragraph{Input representations.}
Table~\ref{tab:supp_inputs} summarizes the input representations and conditioning information of Mahjong.

Speech is represented by 512-dimensional continuous latents reconstructed from Mimi's quantized codes at 12.5 Hz \cite{moshi}. Gesture is represented directly using 319-dimensional SMPL-H-based motion features, without a learned motion codec. These comprise 6D rotations of 52 joints (13 upper-body, 30 hand, and 9 lower-body joints), three-dimensional root translational velocity, and four foot-contact indicators. Gesture features are resampled to 12.5 Hz to match the speech frame rate.

Both streams receive an additional region-indicator channel distinguishing clean reference (1), historical context (0.5), and generation target (0). The gesture stream further includes three frame-quality indicators and one unconditional-view indicator. The quality indicators identify invalid motion-reconstruction frames, excessive joint angular velocities, and excessive wrist rotation\footnote{The first quality indicator is annotated by Seamless Interaction dataset\cite{seamless}. The latter two indicators are automatically computed during data preprocessing, using thresholds of $12\,\mathrm{rad/s}$ for joint angular velocity and $120^\circ$ for wrist rotation.}.
All three indicators are set to zero during generation. The resulting speech and gesture inputs have 513 and 324 dimensions, respectively, before projection into the Transformer hidden space.
Speaker embeddings are 192-dimensional vectors extracted using a pretrained ReDimNet-M encoder \cite{redimnet} and projected into the model's conditioning space.

Phonemes are represented by learned 768-dimensional embeddings, with their onset times providing temporal positions for RoPE. Additional conditioning includes modality-specific guidance strengths and guidance intervals. These conditions are injected through adaptive normalization, while phoneme representations are accessed through cross-attention.

\paragraph{Adaptive conditioning.}
Each block contains three independent adaptive LayerNorm (adaLN) modules. The speech and gesture modules produce shift, scale, and zero-initialized gate parameters for the attention and feed-forward sublayers. The phoneme module produces only shift and scale parameters for the phoneme keys and values.

The speech and phoneme modules receive speech-side conditioning, including the speaker embedding and speech guidance parameters. The gesture module receives gesture-side guidance parameters and a learned null speaker embedding. Gesture-style information is instead provided by the paired speech-gesture reference and multimodal interactions.

\subsection{Phoneme-Duration Prediction}
\label{sec:supp_duration}

Ph-DiT models phoneme durations using flow matching. Its inputs comprise embeddings from the phoneme table shared with MM-DiT, three binary indicators specifying whether each phoneme is word-final, followed by punctuation, or sentence-initial, and learned ordinal positional embeddings supporting sequences of up to 384 phonemes. The model additionally receives the noisy duration state and flow time, together with speaker conditioning. 

Since the duration annotations inherently include inter-word pauses, Ph-DiT implicitly learns the timing of pauses alongside phoneme durations, without requiring a separate pause prediction mechanism. The predicted durations determine the phoneme onset times, while MM-DiT learns how to realize the speech within these intervals, including phoneme lengthening and pauses.

The duration model operates in a Box-Cox-transformed space. For duration $d$ in seconds, the transformation is
\begin{equation}
    y = \frac{d^\lambda - 1}{\lambda},
    \qquad \lambda=-0.09.
\end{equation}
The transformed durations are modeled using flow matching between a Gaussian prior and the target distribution:
\begin{equation}
    x_t=(1-t)x_0+ty,
    \qquad
    v^\star=y-x_0,
\end{equation}
where $x_0$ is sampled from the prior and $t\in[0,1]$. The prior has mean $-3.068$ and standard deviation $1.042$. The duration model is trained to predict $v^\star$ using mean-squared error.

During generation, durations are sampled using 16 Euler steps. Samples are constrained to the transformed equivalents of $[0.001,1.526]$ seconds before applying the inverse Box--Cox transformation. Predicted durations are accumulated to obtain phoneme onset times, while their sum determines the required number of speech and gesture frames.

\paragraph{Duration self-consistency training.}
During generation, MM-DiT uses phoneme positions derived from Ph-DiT predictions rather than ground-truth alignments. To reduce this training--generation mismatch, we occasionally replace aligned phoneme onsets with sampled ones during MM-DiT training.
During training, this procedure begins after $n$ training steps (before $n$ training steps, the phoneme onsets are from the ground-truth phoneme onsets of the sample). Each sample has a probability of 0.5 of using predicted durations, provided that
\begin{equation}
    \frac{2}{3}
    \leq
    \frac{\sum_i \hat d_i}{\sum_i d_i}
    \leq
    \frac{3}{2},
\end{equation}
where $\hat d_i$ and $d_i$ denote sampled and ground-truth phoneme durations, respectively. That is to say, if the predicted durations are far from the ground truth, the MM-DiT model should consider the ground-truth duration. When training on Seamless Interaction, we set $n=45000$ and when fine-tuning together with BEAT2, we set $n=6000$.

The first phoneme onset is preserved, and the remaining onsets are reconstructed by accumulating sampled durations. If the duration-ratio constraint is not satisfied, the original alignments are kept. The phoneme sequence, speech and gesture targets, and target sequence length are unchanged. Sampling is performed without gradient propagation through the predicted durations.

The observed acceptance rate of the duration-ratio constraint in the training stage is approximately 94\%, corresponding to sampled onset positions being used for approximately 47\% ($94\% \times 0.5$) of samples after $n$.

We also monitor the Pearson correlation between sampled phoneme durations and ground-truth durations obtained from forced alignment. Both are represented in the Box--Cox-transformed domain, and the correlation is computed over all valid phonemes within each training mini-batch. 
In the first training stage (only in Seamless Interaction), the correlation increases from 0.049 at 2,000 steps to 0.205 at 30,000 steps. 
In the second training stage (finetuning with BEAT2), the correlation on the Seamless Interaction subsets remains nearly unchanged, increasing slightly from 0.328 to 0.331 on \textit{improvised} and from 0.317 to 0.320 on \textit{naturalistic}. The correlation on BEAT2 improves more substantially, increasing from 0.275 during steps 0--500 to 0.346 during steps 4,000--6,000, before stabilizing at approximately 0.440 between steps 20,000 and 40,000.

\subsection{Three-Tier Diffusion Forcing}
\label{sec:supp_three_tier}

Each MM-DiT training segment contains up to three regions: a clean speech-gesture reference, historical speech and gesture, and the current generation target.

For each modality, the noisy representation is constructed as
\begin{equation}
    \mathbf{z}_t=(1-t)\mathbf{x}+t\boldsymbol{\epsilon},
    \qquad
    \boldsymbol{\epsilon}\sim\mathcal{N}(\mathbf{0},\mathbf{I}),
\end{equation}
where $t=0$ corresponds to clean data and $t=1$ to noise.

The three regions use different noise assignments:

\begin{itemize}
    \item \textbf{Reference:} Clean speech and gesture from the reference recording are provided without corresponding transcript conditioning. Reference frames are excluded from the flow-matching loss.

    \item \textbf{History:} Preceding speech and gesture frames, together with their phoneme context, receive a separately sampled historical noise level $t_H$. Historical frames contribute to the training loss.

    \item \textbf{Target:} Future speech and gesture frames receive the sampled flow-matching noise level $t$ and are supervised to predict their clean representations.
\end{itemize}

Within each region, the noise level is shared across its frames and both modalities, rather than independently sampled for every frame.

During training, 75\% of samples include a historical region. For these samples, the first 10\%-50\% of frames in the generation segment are designated as history, while the remaining frames serve as generation targets.  
The history noise level is sampled from $\mathcal{U}(0,0.25)$ with probability 0.75 and from $\mathcal{U}(0,1)$ otherwise. Historical frames have a loss weight of 1, while clean reference frames have zero loss weight.

Reference, history, and target regions are identified by scalar region markers (i.e., region indicator) of 1, 0.5, and 0, respectively. These markers are appended to the corresponding modality representations.

During generation, historical context consists of previously generated speech and gesture, rather than ground-truth frames. We use a fixed historical noise level of $t_H=0.15$, allowing the model to condition continuation on partially noised generated context while retaining a clean reference.

\subsection{Built-In Classifier-Free Guidance}
\label{sec:supp_cfg}

Following Improved MeanFlow \cite{imf}, Mahjong incorporates classifier-free guidance (CFG) into MM-DiT training, allowing guided velocities to be predicted without additional network evaluations during generation.

\paragraph{Conditional and unconditional views.}
For each training sample, we randomly select either a conditional or an unconditional view. The unconditional view is selected with probability 0.1, while the remaining samples use the conditional view.

In the conditional view, the model receives the input phonemes, speaker conditioning, and the clean paired speech-gesture reference if one is included in the training segment. The reference is sampled from another part of the same recording and is independent of the speaker embedding extracted by ReDimNet\footnote{In this paper, we use the ReDimNet-M.} \cite{redimnet}.

In the unconditional view, the phoneme sequence is replaced by four learnable null tokens, the speech-side ReDimNet speaker embedding is replaced by a learned null embedding, and the clean reference is removed. Both views retain the same noised historical speech and gesture. Therefore, the two views differ in phoneme, speaker, and reference conditioning, but not in the historical context.

\paragraph{Speaker embedding dropout.}
In addition to selecting the unconditional view, we apply random replacement of the ReDimNet speaker embedding during conditional training.

For every conditional-view sample, the speech-side speaker embedding is replaced by a learned null embedding with probability 0.1. If the training segment also contains a clean paired speech-gesture reference, a second, independent replacement is applied with probability 0.75. Consequently, the probability of replacing the speaker embedding in such samples is $1-(1-0.1)(1-0.75)=0.775.$

Thus, conditional-view samples with a clean reference use the null speaker embedding with probability 0.775, while those without a clean reference use it with probability 0.1. In both cases, only the ReDimNet speaker embedding is replaced; the phoneme conditioning and any available clean reference remain unchanged. This encourages the model to use the reference speech for voice imitation rather than relying exclusively on the speaker embedding.

For unconditional-view samples, the speaker embedding is always replaced by the learned null embedding.

\paragraph{Guidance strengths and intervals.}
For each modality $m\in\{\mathrm{sp},\mathrm{g}\}$, we independently sample a guidance strength
\begin{equation}
    \omega_m\sim\mathcal{U}(1,4).
\end{equation}
We also sample a guidance interval $[a,b]$ along the flow time $t\in[0,1]$. Half of the training samples use the full interval $[0,1]$. For the other half, we independently sample
\begin{equation}
    a\sim\mathcal{U}(0,0.5),
    \qquad
    b\sim\mathcal{U}(0.5,1).
\end{equation}
The effective guidance strength is
\begin{equation}
    \omega_m'=
    \begin{cases}
        \omega_m, & t\in[a,b],\\
        1, & t\notin[a,b].
    \end{cases}
\end{equation}
The guidance strengths and interval endpoints are provided to MM-DiT as conditioning inputs.

\paragraph{Guided training target.}
For each modality, the ordinary flow-matching target is
\begin{equation}
    \mathbf v^m=\boldsymbol{\epsilon}^m-\mathbf x^m.
\end{equation}
We additionally obtain conditional and unconditional velocity predictions, denoted by $\mathbf v_c^m$ and $\mathbf v_u^m$, using the current MM-DiT with gradients disabled. Both evaluations use the same noisy history and target.

Following the self-distillation formulation in \cite{imf}, the guided target is
\begin{equation}
    \widetilde{\mathbf v}^{m}
    =
    \operatorname{sg}\!\left[
        \mathbf v^{m}
        +
        \left(1-\frac{1}{\omega_m'}\right)
        (\mathbf v_c^{m}-\mathbf v_u^{m})
    \right],
    \label{eq:supp_built_in_cfg}
\end{equation}
where $\operatorname{sg}$ denotes stop-gradient. This is the same formulation as in the main paper.

The guidance-adjusted velocity $\widetilde{\mathbf v}^{m}$ reduces to the standard flow-matching velocity in the following cases:

\begin{itemize}
    \item \textbf{Outside the guidance interval:}
    When $t\notin[a,b]$, we have $\omega_m'=1$, so the guidance correction is zero and
    $\widetilde{\mathbf v}^{m}
    =\operatorname{sg}(\mathbf v^{m})$.

    \item \textbf{Identical conditional and unconditional predictions:}
    When $\mathbf v_c^{m}=\mathbf v_u^{m}$, their difference vanishes, and the target reduces to standard flow matching.

    \item \textbf{Unconditional training samples:}
    For samples assigned to the unconditional view, we explicitly use the standard flow-matching velocity $\operatorname{sg}(\mathbf v^{m})$, regardless of the sampled guidance interval.

\end{itemize}
Historical frames are always supervised using the standard flow-matching velocity $\mathbf v^m$, even for conditional-view samples. For generation-target frames, the guidance-adjusted velocity $\widetilde{\mathbf v}^m$ is used when guidance is active; otherwise, supervision reduces to the standard flow-matching velocity.
Clean reference frames are excluded from the loss. All velocity supervision signals are detached from the computation graph before calculating the loss. Consequently, no gradients propagate through the auxiliary conditional and unconditional evaluations used to construct the guidance-adjusted velocity.

\paragraph{Guidance during generation.}
During generation, MM-DiT directly predicts guided velocities using one network evaluation per integration step, without a separate unconditional evaluation. We use the full guidance interval $[0,1]$, with speech and gesture guidance strengths of 6 and 2, respectively. Note that the speech and gesture guidance strengths are selected based on the validation set of BEAT2. The speech guidance strength of 6 is outside the range $[1,4]$ used during training. Ph-DiT is trained and sampled without CFG.

\subsection{Training and Optimization}
\label{sec:supp_training}

Mahjong is trained by 2 to 4 NVIDIA GH200. Ph-DiT and MM-DiT are optimized jointly using a single training objective and AdamW optimizer \cite{adamw}.

Let $\ell_{\mathrm{sp}}$ and $\ell_{\mathrm{g}}$ denote the masked flow-matching losses for speech and gesture, respectively. Each is computed by summing the squared prediction error over feature dimensions and averaging over supervised frames. Both historical and target frames contribute to these losses, while reference and padding frames are excluded.

Following the adaptive loss weighting of Improved MeanFlow, define
\begin{equation}
    \mathcal{A}(\ell)
    =
    \frac{\ell}{\operatorname{sg}(\ell+0.01)},
\end{equation}
where $\operatorname{sg}$ denotes stop-gradient. The overall loss is
\begin{equation}
    \mathcal{L}
    =
    \mathbb{E}_{\mathrm{batch}}
    \left[
        \mathcal{A}(\ell_{\mathrm{sp}})
        +
        \mathcal{A}(\ell_{\mathrm{g}})
    \right]
    +
    0.1\mathcal{L}_{d},
\end{equation}
where $\mathcal{L}_d$ is the phoneme-duration flow-matching loss, averaged over valid phonemes. The duration loss is not adaptively normalized.

As shown in Table \ref{tab:supp_training_config}, we jointly optimize MM-DiT and Ph-DiT using a single AdamW optimizer with $\beta_1=0.9$, $\beta_2=0.95$, and zero weight decay. The learning rate increases linearly from zero to $10^{-4}$ over the first 6,000 optimizer updates and remains constant thereafter. Each parameter update averages gradients from four mini-batches of 64 samples, giving an effective batch size of 256. The global gradient norm is clipped to 1.0 after accumulation. We set duration self-consistency starting step ($n$) to 45,000. The total training steps on Seamless interaction are set to 300k. Effective batch size is 256 ($bs=64$ with $grad\_accum =4$).

When training with BEAT2, we continued training from the preceding checkpoint for 40,000 optimizer updates using BEAT2 and Seamless Interaction data. The training data sources were alternated across optimizer updates in a 2:1:1 ratio (BEAT2, Seamless Interaction \textit{improvised}, and \textit{naturalistic}). Each optimizer update accumulated gradients from four mini-batches of 64 samples, yielding an effective batch size of 256. We used AdamW with a learning rate of $10^{-4}$, linearly warmed up over the first 1,500 optimizer updates and held constant thereafter. Duration self-consistency starting step is set to 6,000 for fine-tuning with BEAT2. The model parameters and EMA weights were initialized from the preceding stage, while the optimizer state was reset.

We maintain an exponential moving average (EMA) of the model parameters with a step-dependent decay
\begin{equation}
    \beta_{\mathrm{EMA}}(n)
    =
    \min\left(
        0.9999,\frac{1+n}{10+n}
    \right),
\end{equation}
where $n$ denotes the number of parameter updates within the training stage. EMA parameters are used for generation.

\begin{table}[t]
\centering
\caption{Training configuration.}
\label{tab:supp_training_config}
\small
\begin{tabular}{ll}
\toprule
Configuration & Value \\
\midrule
Optimizer & AdamW \\
AdamW $\beta_1$, $\beta_2$ & 0.9, 0.95 \\
Weight decay & 0 \\
Learning rate & $1\times10^{-4}$ \\
linear warm-up steps & 6k/1.5k\\
LR decay & None \\
Micro-batch size & 64 \\
Gradient accumulation & 4 \\
Effective batch size & 256 \\
Gradient clipping & 1.0  \\
EMA decay & 0.9999 \\
\midrule
Training on Seamless Interaction & 300k\\
Fine-tuning steps & 40k \\
Duration loss weight & 0.1 \\
Duration self-consistency probability & 0.5  \\
Self-consistency start & 45k/6k  \\
\bottomrule
\end{tabular}
\end{table}

\paragraph{Gradient flow.}
Table~\ref{tab:gradient_flow} summarizes the trainable parameters and their gradient contributions from the speech, gesture, and phoneme-duration losses. Although Ph-DiT and MM-DiT are jointly optimized using a single AdamW optimizer \cite{adamw}, the losses propagate through different parameter groups.

Within MM-DiT, joint self-attention enables both speech and gesture losses to update the shared transformer parameters and both modality input projections. However, each modality-specific output projection receives gradients only from its corresponding loss, as do certain parameters in the final transformer block.

The phoneme-duration loss updates Ph-DiT and shared conditioning parameters, but speech and gesture losses do not propagate into Ph-DiT because sampled durations are detached before being used for MM-DiT conditioning. The shared phoneme embedding table receives gradients from all three losses, whereas the learnable null-phoneme tokens receive gradients only from speech and gesture losses on unconditional samples. The shared speaker conditioning parameters have different gradient paths: the null-speaker embedding receives both speech and gesture gradients through MM-DiT, regardless of speaker dropout, and duration gradients when speaker conditioning is dropped in Ph-DiT. Conversely, the speaker embedding projection receives gradients only when actual speaker conditioning is retained in the corresponding DiT.

\begin{table*}[t]
\centering
\caption{Trainable parameter counts and gradient contributions from the speech, gesture, and phoneme-duration losses. ``Yes'' indicates that a loss can propagate gradients to the corresponding parameters. ``Yes(Keep)'' and ``Yes(Drop)'' indicate that gradients propagate only when speaker conditioning is retained or dropped in the corresponding DiT, respectively. Speaker dropout is applied differently in MM-DiT and Ph-DiT. ``Yes(Cond.)'' and ``Yes(Uncond.)'' indicate that gradients propagate only for conditional and unconditional samples, respectively. Parameters shared between the two DiTs are counted only once.}
\label{tab:gradient_flow}
\small
\begin{tabular}{@{}lrrrr@{}}
\toprule
\textbf{Module} &
\textbf{\# Parameters} &
\textbf{Speech loss} &
\textbf{Gesture loss} &
\textbf{Duration loss} \\
\midrule
\multicolumn{5}{@{}l}{\textit{MM-DiT-specific parameters}} \\
MM-DiT block parameters (both modality losses) & 292,803,584 & Yes & Yes & -- \\
Speech-specific parameters in the final block & 2,360,960 & Yes & -- & -- \\
Gesture-specific parameters in the final block & 2,360,960 & -- & Yes & -- \\
Speech input projection & 394,752 & Yes & Yes & -- \\
Gesture input projection & 249,600 & Yes & Yes & -- \\
Speech output projection & 394,496 & Yes & -- & -- \\
Gesture output projection & 246,079 & -- & Yes & -- \\
Conditioning embeddings & 4,333,056 & Yes & Yes & -- \\
Learnable null-phoneme tokens & 3,072 & Yes(Uncond.) & Yes(Uncond.) & -- \\
\textit{Subtotal} & 303,146,559 & & & \\
\midrule
\multicolumn{5}{@{}l}{\textit{Ph-DiT-specific parameters}} \\
Ph-DiT parameters & 3,153,408 & -- & -- & Yes \\
\textit{Subtotal} & 3,153,408 & & & \\
\midrule
\multicolumn{5}{@{}l}{\textit{Shared conditioning parameters}} \\
Phoneme embedding table & 95,232 & Yes(Cond.) & Yes(Cond.) & Yes \\
Learnable null-speaker embedding & 768 & Yes & Yes & Yes(Drop) \\
Speaker embedding projection & 148,224 & Yes(Keep) & Yes(Keep) & Yes(Keep) \\
\textit{Subtotal} & 244,224 & & & \\
\midrule
\textbf{Total} & \textbf{306,544,191} & & & \\
\bottomrule
\end{tabular}
\end{table*}

\subsection{Chunk-wise Autoregressive Generation}
\label{sec:supp_inference}
Long-form synthesis is performed through successive text segments. For each segment, Ph-DiT first samples phoneme durations, determining its generation timeline. MM-DiT then generates speech and gesture together, conditioned on the phoneme representations, the fixed clean reference, and historical context when available.

The reference consists of 63 frames (5.04 seconds) of paired speech and gesture and remains fixed throughout generation. The historical context is extracted from the end of the preceding generated target. Its nominal length is 26 frames, with the starting position adjusted to a nearby word boundary. No historical context is used for the first generated segment.

For subsequent segments, the historical frames are re-noised to $t_H=0.15$. They remain at this noise level until the target denoising trajectory reaches the same level, after which history and target are denoised together. The re-denoised history is discarded from the final output, and only newly generated frames are kept. The next segment's history is extracted from these newly generated target frames.


As described in Sec.~\ref{subsec:preprocessing}, transcript segmentation generally follows sentence and pause boundaries, but may also introduce within-sentence splits to satisfy segment-length constraints. We refer to boundaries not introduced by such length-constrained splits as ordinary segment boundaries.

At ordinary segment boundaries, MM-DiT generates six additional text-free junction frames (0.48 seconds at 12.5 Hz). These frames have no assigned phoneme onsets and are generated jointly in the speech and gesture streams. At length-constrained within-sentence splits, the junction frames are omitted to avoid introducing artificial pauses, while autoregressive continuation proceeds using the preceding generated context. No post-generation gesture smoothing or interpolation is applied.
For Seamless Interaction \cite{seamless}, we observe that the SMPL-H parameters provided by the dataset exhibit noticeable inaccuracies in lower body estimation, likely due to limited camera views and body occlusions during data capture. Similar observations can be found in \cite{dyadit}. 
Thus, after predicting the positions of all the 52 joints, we fix the lower body joints and only illustrate the 43 joints (upper body and hand joints). For BEAT2 \cite{emage}, Mahjong predicts all the joints and illustrates them following the GENEA protocol \cite{genea}.
Table~\ref{tab:supp_inference_settings} summarizes the parameters.

\begin{table}[t]
\centering
\caption{Generation settings.}
\label{tab:supp_inference_settings}
\small
\begin{tabular}{@{}ll@{}}
\toprule
Parameter & Value \\
\midrule
Reference length & 63 frames (5.04 s) \\
Ph-DiT integration & 16 Euler steps \\
MM-DiT integration & 32 Euler steps \\
Speech CFG strength & 6 \\
Gesture CFG strength & 2 \\
Guidance interval & $[0,1]$ \\
History length (nominal) & 26 frames \\
Historical noise level & $t_H=0.15$ \\
Junction & 6 frames (0.48 s) \\
\bottomrule
\end{tabular}
\end{table}

\section{Evaluation Metrics and Protocols}
\label{sec:eval metrics and protocols}
\paragraph{Reference selection.}
There are two reference selections: \textit{other-ref.} and \textbf{conti.}
In the \textbf{conti.} setting, the initial reference segment is not generated and is also excluded from generation-quality metrics. 

\paragraph{Evaluation datasets.}
For Seamless Interaction, we evaluate both the \textit{improvised} and \textit{naturalistic} subsets.  
We additionally evaluate the single-segment generation on the Seamless Interaction test set.
For long-form evaluation, we additionally show the results on the 11-segment chains. The total ground-truth duration of the long-form evaluation segments ranges from 36 to 145 seconds, excluding reference segments and real pauses between the segments. We generate three samples per recording with different seeds and calculate the average of the generated samples.

Furthermore, we additionally evaluate the 30 longest samples (in terms of segment count) available in the test set, comprising 7 samples from \textit{improvised} and 23 from \textit{naturalistic}. Note that in terms of duration, 28 of these 30 samples rank within the top 30 by duration. These samples (chains) contain 16--28 target segments (549 segments in total). Their total ground-truth target durations range from 2.31 to 4.11 minutes, averaging 3.2 minutes, with 19 chains lasting at least three minutes. 
Given the limited sample size, these results are presented as exploratory evidence of extended generation.

For BEAT2, we evaluate the complete 265 recordings from the BEAT2 English test set. In both Seamless Interaction and BEAT2 datasets, Mahjong generates speech and gestures segment by segment. The length of each segment is determined by the transcripts, rather than using fixed-duration generation blocks.

\paragraph{Comparison protocols.}
We compare Mahjong with existing text-conditioned joint speech-and-gesture generation (TTSG) methods and speech-driven gesture generation (SDG) methods. 
Although several methods use related evaluation tools derived from EMAGE, their reported results differ in evaluation units, sampling procedures, joint representations, and ground-truth processing. We therefore distinguish evaluations performed under a common protocol from results reported in the original publications.

\textit{GENEA benchmark.}
We follow the official GENEA leaderboard evaluation protocol \cite{genea} for objective gesture comparisons. The objective evaluation covers all 265 complete BEAT2 English test recordings, with five generated samples per recording, using the full-body SMPL-X representation. The metrics are based on the EMAGE evaluation tools. 
The GENEA subjective evaluation instead uses 108 selected segments of 7--12 seconds and separately assesses motion realism and speech--gesture alignment through pairwise judgments with 5 scales (clearly left better, slightly left better, neutral, slightly right better, and clearly right better). 

\textit{Gelina.}
Gelina \cite{gelina} is the external TTSG model that we reproduce using its publicly released code and checkpoints. The original Gelina paper evaluates speech and gesture generation on BEAT2 using its own evaluation procedure. In particular, its FGD-Body metric excludes finger motion.

We additionally evaluate Gelina under our long-form generation protocol, following the same transcript-based segmentation and \textit{conti.} setting as Mahjong. For gesture evaluation, we use the GENEA metric implementation. We also report per-segment speech and gesture metrics under a common evaluation pipeline.

Gelina occasionally terminates autoregressive generation before completing the requested target sequence. Across five generation seeds, 71--92 target segments per seed are missing, corresponding to an average failure rate of approximately 6.3\%. For matched Mahjong--Gelina comparisons, we retain recordings for which Gelina successfully generates all required target segments. These comparisons therefore use a reduced evaluation subset, distinct from the complete 265-recording GENEA objective evaluation.

Since Gelina does not generate articulated finger motion, we assign a fixed hand pose to the missing finger joints when evaluating its output using full-body metrics. We additionally report gesture metrics restricted to the joints generated by Gelina, allowing comparisons without the fixed finger joints.

Therefore, our re-evaluated Gelina results are not directly equivalent to those reported in its original publication \cite{gelina}, which uses different segmentation, joints, and evaluation procedures.

\textit{Contemporaneous methods.}
In the main text, we also discuss three contemporaneous works: DualTrack \cite{dualtrack}, PASPA \cite{paspa}, and DynaConTalk \cite{dynacontalk}.

DualTrack \cite{dualtrack} addresses TTSG and evaluates 43 selected BEAT2 recordings in four languages, including 22 English recordings. 
It generates 7.68-second sequences, using a 77-joint SOMA skeleton \cite{soma}. Then the SOMA skeleton is converted to SMPL-X. Gesture quality is assessed using full-body and body-only (w/o fingers) FGD with a frozen Gelina/EMAGE encoder and 240-frame evaluation windows. This differs from our evaluation on the complete English test set. For speech, DualTrack uses Whisper-large-v3-based \cite{whisper} WER and NISQA-TTS \cite{nisqa} for speech naturalness.

PASPA \cite{paspa} and DynaConTalk \cite{dynacontalk} are SDG methods. 
PASPA \cite{paspa} uses blockwise generation with 64-frame blocks. It reports results for the BEAT2 single-speaker subset and full all-speakers test set. Its main evaluation does not explicitly specify whether objective metrics are aggregated over complete recordings or fixed-length segments. For long-form evaluation, PASPA considers rollouts of 10, 30, and 60 seconds and evaluates the final ten seconds of each rollout.

DynaConTalk \cite{dynacontalk} follows the RAG-Gesture evaluation setting on the official BEAT2 all-speakers split. It generates complete motion sequences using 64-frame windows, an eight-frame history, and four-frame boundary blending. Its official implementation also provides a 10-second chunk-based evaluation procedure, with ground-truth motion resampled from 30 to 15 Hz and interpolated back to 30 Hz. 

These implementation details distinguish their reported results from our whole-recording GENEA evaluation.
We cite the published results of these contemporaneous methods. Although their metrics are based on related EMAGE evaluation tools, differences in evaluation scope, sampling, joint coverage, and preprocessing prevent strict numerical comparisons. 
Furthermore, SDG methods receive recorded speech as input, whereas Mahjong jointly generates speech and gestures from text (TTSG). Comparisons across these tasks therefore assess generation quality under different conditioning requirements.

\subsection{Speech Evaluation Metrics}
\paragraph{Word error rate (WER).}
We measure speech intelligibility using word error rate (WER). Generated speech is transcribed using Whisper-large-v3, and the resulting transcription is compared against the reference text.

We report corpus-level WER:
\begin{equation}
    \mathrm{WER}
    =
    \frac{\sum_i (S_i+D_i+I_i)}
         {\sum_i N_i},
\end{equation}
where $S_i$, $D_i$, and $I_i$ are the numbers of substitutions, deletions, and insertions for sample $i$, respectively, and $N_i$ is the number of words in its reference transcription. This aggregates word-level errors across the evaluation corpus rather than averaging the WER of individual samples.

\paragraph{Speech quality.}
We use UTMOS \cite{utmos} and NISQA \cite{nisqa} to estimate perceptual speech quality. Both metrics operate on the generated waveform, with higher scores indicating better predicted speech quality.

We report the NISQA overall score in the main evaluation and include NISQA-TTS scores for comparison with DualTrack \cite{dualtrack}. Unlike WER, these quality scores are computed for individual speech segments and subsequently averaged.

\paragraph{Speaker similarity (SpkSim).}
We evaluate voice imitation and speaker identity consistency using speaker embeddings extracted by a WavLM-large-based ECAPA-TDNN speaker verification model. WavLM-large extracts frame-level features, and ECAPA-TDNN aggregates these features into a 256-dimensional speaker embeddings. Speaker similarity is measured by the cosine similarity between the corresponding embeddings.

We consider two comparisons:
\begin{itemize}
    \item \textit{Similarity to reference:} The generated speech segment is compared with the real speech reference used to condition the model. This measures how well the generated voice preserves the reference speaker's characteristics.
    \item \textit{Similarity to previous segment:} The generated speech segment is compared with the preceding generated speech segment. This measures local speaker identity consistency during autoregressive generation and is computed from the second generated segment onward.
\end{itemize}
These two measures are complementary. High similarity between consecutive segments does not necessarily imply that the generated voice remains close to the original reference speaker.

\subsection{Gesture Evaluation Metrics}
\paragraph{F\'echet Gesture Distance.}
For BEAT2, we follow the objective metrics of GENEA \cite{genea}. FGD is computed based on EMAGE \cite{emage}. All the SDG methods in the GENEA leaderboard follow the same protocol. Furthermore, the so-called geometric Fr\'echet Inception Distance ($\mathrm{FID}_g$) \cite{geoFD} is also computed in the GENEA leaderboard \cite{genea}.

\paragraph{Static and kinetic Fr\'echet Distance.}
For Seamless Interaction, we evaluate static and kinetic Fréchet distances (FD) directly on joint-position features, without a learned feature extractor, following the raw-geometry protocol of DyaDiT \cite{dyadit}. These metrics are distinct from the encoder-based FGD used for the BEAT2 GENEA evaluation.

\paragraph{Peak Jerk.}
Following the code of the jerk-based transition analysis introduced by FlowMDM \cite{flowmdm}, we compute a frame-wise jerk score as the maximum L1 norm of the third-order position difference across the 43 evaluated joints. For each evaluation setting, we first average these scores across all 12-frame windows at each relative temporal position, and then take the maximum of the averaged curve as Peak Jerk (PJ). 

\paragraph{Style Feature Distance (SFD).}
We evaluate reference-conditioned gesture-style imitation using Style Feature Distance (SFD), adapted from PersonaGesture \cite{personagesture}. Unlike the original formulation, which compares generated motion with a speaker-level style profile, we directly compare each generated segment with the gesture reference provided to Mahjong.

We extract nine style features from the 312-dimensional joint-rotation representation, consisting of the 6D rotations of 52 SMPL-H joints sampled at 12.5 Hz. These features include the mean and standard deviation of first-order frame-difference magnitudes, the mean and standard deviation of second-order frame-difference magnitudes, the standard deviation of all rotation values, three relative motion-energy ratios (upper versus lower body, left versus right arm, and both hands versus the remaining body), and the dominant frequency above 0.5 Hz in the first-order difference-magnitude sequence.

Let $\boldsymbol{\phi}(\mathbf{g})\in\mathbb{R}^9$ and $\boldsymbol{\phi}(\mathbf{r})\in\mathbb{R}^9$ denote the style feature vectors of a generated gesture segment $\mathbf{g}$ and its reference $\mathbf{r}$, respectively. We compute
\begin{equation}
    \mathrm{SFD}(\mathbf{g},\mathbf{r})
    =
    \left\|
    \frac{
        \boldsymbol{\phi}(\mathbf{g})
        -
        \boldsymbol{\phi}(\mathbf{r})
    }{
        \boldsymbol{\sigma}_{s}
    }
    \right\|_2,
\end{equation}
where $\boldsymbol{\sigma}_{s}\in\mathbb{R}^9$ contains the per-feature standard deviations estimated from other real test segments of speaker $s$, excluding the reference segment. Division is performed element-wise.

The reference features are computed from the 63 frames of the actual reference supplied to the model. We compute SFD independently for each generated segment, average the scores across segments for each sampling seed, and then average across seeds. Lower SFD indicates greater similarity to the reference in the selected motion-style features.

Compared with PersonaGesture, our formulation uses the reference segment itself rather than the mean style profile of a speaker, and computes features at 12.5 Hz instead of 30 Hz.

\paragraph{Subjective gesture evaluation.}
Following the GENEA leaderboard protocol \cite{genea}, we separately evaluate motion realism and speech-gesture alignment (SGA) to avoid confounding visual motion quality with multimodal correspondence.

For motion realism, participants compare pairs of silent gesture animations and judge which character gestures more like a real person. Preferences are collected on a five-level pairwise scale and aggregated into Elo ratings \cite{elo}.

For SGA, we use the audio-mismatching protocol. Participants compare two videos containing identical gesture motion but different speech audio: one correctly matched and one mismatched with speech from another segment of the same speaker. By keeping the motion identical, this protocol eliminates differences in motion realism between the compared stimuli. We report the weighted preference rate (WPR) for the correctly matched audio.

\textbf{Weighted Preference Rate (WPR).}
Following the GENEA leaderboard \cite{genea}, we quantify speech--gesture alignment using WPR for correctly matched speech. Participants indicate a clear preference, a slight preference, or no preference between matched and mismatched stimuli. Clear preferences receive twice the weight of slight preferences, while ties contribute equally to both conditions.

Let $n_{\mathrm{MC}}$ and $n_{\mathrm{MS}}$ denote the numbers of clear and slight preferences for matched speech, respectively; $n_{\mathrm{UC}}$ and $n_{\mathrm{US}}$ denote the corresponding preferences for mismatched speech; and $n_{\mathrm{T}}$ denotes ties. We compute
\begin{equation}
\mathrm{WPR}
=
\frac{
2n_{\mathrm{MC}} + n_{\mathrm{MS}} + 0.5n_{\mathrm{T}}
}{
2n_{\mathrm{MC}} + n_{\mathrm{MS}} + n_{\mathrm{T}}
+ n_{\mathrm{US}} + 2n_{\mathrm{UC}}
}.
\end{equation}
A WPR of 0.5 corresponds to chance-level preference, while values above 0.5 indicate that correctly matched speech is preferred over mismatched speech. 

Note that WPR is also applied in the subjective evaluation of the reference-conditioned imitation.

\section{Phoneme Duration Evaluation}
\label{sec:supp_duration_eval}
\paragraph{Phoneme onset timing.}
We evaluate the phoneme durations sampled by Ph-DiT against forced-alignment durations on the Seamless Interaction and BEAT2 test sets, comprising more than 11,000 segments with three sampling seeds each. The predicted phoneme onset times are obtained by cumulatively summing the sampled durations. Consequently, onset-time differences can accumulate over the course of a segment.

Table~\ref{tab:supp_duration_prediction} reports the median absolute difference between sampled and forced-alignment phoneme onset times. 
For each temporal interval, we consider all phonemes whose forced-alignment onset falls within that interval, across all test segments and sampling seeds. The first phoneme of each segment is excluded because its onset is fixed at the segment start.

Since Ph-DiT samples durations probabilistically rather than predicting them deterministically (the strength of probabilistically modeling of phoneme has been explained in \cite{matchttsg,mehta2024fake}), we additionally report onset differences between two samples generated for the same segment using different random seeds. This provides a reference for the variability introduced by stochastic duration sampling.

\begin{table*}[t]
\centering
\caption{Median absolute phoneme onset differences (ms) across temporal intervals, grouped by forced-alignment onset time within each segment. Results are pooled over three sampling seeds, excluding the first phoneme of each segment. The last row measures the difference between two independently sampled duration sequences for the same segment, rather than the difference from forced alignment.}
\label{tab:supp_duration_prediction}
\small
\begin{tabular}{@{}lcccccc@{}}
\toprule
\textbf{Dataset} &
\textbf{0--2 s} &
\textbf{2--4 s} &
\textbf{4--6 s} &
\textbf{6--8 s} &
\textbf{8--10 s} &
\textbf{10--15 s} \\
\midrule
Seamless \textit{improvised}
& 270 & 667 & 876 & 1,029 & 1,116 & 1,383 \\
Seamless \textit{naturalistic}
& 277 & 693 & 923 & 1,125 & 1,209 & 1,523 \\
BEAT2
& 331 & 605 & 779 & 895 & 992 & 1,235 \\
\midrule
Overall
& 281 & 673 & 887 & 1,060 & 1,143 & 1,424 \\
Between two samples (overall)
& 269 & 592 & 756 & 864 & 949 & 991 \\
\bottomrule
\end{tabular}
\end{table*}

\paragraph{Segment-level total duration.}
We also evaluate the total duration predicted by Ph-DiT. For each segment $i$ and sampling seed $r$, we compute the ratio between the sum of sampled phoneme durations and the corresponding sum of forced-alignment durations:
\begin{equation}
    R_i^{(r)}
    =
    \frac{\sum_{j=1}^{N_i}\hat{d}_{i,j}^{(r)}}
         {\sum_{j=1}^{N_i}d_{i,j}},
\end{equation}
where $\hat{d}_{i,j}^{(r)}$ and $d_{i,j}$ denote the sampled and forced-alignment durations of phoneme $j$, respectively, and $N_i$ is the number of phonemes in segment $i$.

The forced-alignment durations cover the complete segment, including pauses, which are merged into the durations of preceding phonemes (consistent with phoneme preprocessing). 
Across all evaluated segments from the test sets, the median duration ratio is 0.942, indicating that the predicted total duration of a typical segment is approximately 5.8\% shorter than its forced-alignment reference. This ratio is computed separately for each segment before taking the median across all segments, rather than aggregating durations at the recording level.

\paragraph{Analysis of duration underestimation.}
To better understand this duration shortfall, we examine the sampled duration distributions and their differences from forced alignment. The median individual phoneme duration is similar between the two, but the sampled distributions have shorter upper tails. Across Seamless \textit{improvised}, Seamless \textit{naturalistic}, and BEAT2, the 99th-percentile forced-alignment durations are 785 ms, 880 ms, and 780 ms, respectively, compared with 711 ms, 732 ms, and 692 ms for sampled durations.

The shortfall is particularly pronounced for word-final phonemes, whose duration sums are 90--94\% of the corresponding forced-alignment sums, compared with 95--97\% for word-internal phonemes. Word-final phonemes account for 66\%, 71\%, and 40\% of the aggregate duration shortfall on the three test sets, respectively. These phonemes may include subsequent pauses, making them more likely to have long durations.

Furthermore, after segmentation of the transcripts, sampled durations are capped at 1.526 seconds. In the preprocessing, the longer pauses (more than 1.52s, i.e., 19 frames in this work) between the segments are not included in the phoneme duration. Although only 0.07--0.18\% of forced-alignment phonemes exceed this limit, these phonemes account for approximately 27--34\% of the measured aggregate duration shortfall. A similar pattern is observed in the training data, suggesting that this underestimation is not solely a consequence of test-set distribution shift.

These findings reveal a systematic tendency to underestimate segment duration, particularly for long and word-final phonemes. While incorporating pauses into phoneme durations may contribute to this behavior, its exact causes require further investigation. 
Nevertheless, the speech evaluations reported in the main paper and subsequent sections demonstrate low WER and favorable UTMOS and NISQA scores, suggesting that this duration bias does not prevent Mahjong from generating intelligible, high-quality speech. 

\section{Additional Experimental Results}
\label{sec:supp_additional_results}

\subsection{Single-Segment Generation on Seamless Interaction}
\label{sec:supp_single_segment}
We first evaluate Mahjong on individual test segments from Seamless Interaction, without autoregressive continuation. This evaluation covers 18,863 segments (including \textit{other ref.} and \textit{conti.} settings), with three generation seeds.

Table~\ref{tab:supp_single_segment} summarizes speech quality and speaker similarity. Mahjong achieves a WER of 0.0719, compared with 0.0618 for the recorded speech, indicating that most of the input text is reproduced correctly. The generated speech also receives UTMOS and NISQA scores of 3.051 and 4.308, respectively, exceeding the corresponding predicted quality scores of the recorded speech. Speaker similarity to the reference is 0.609, compared with 0.692 for the recorded speech.

For gesture generation, the pooled static Fr\'echet distance over 43 upper-body joints is $0.0266\pm0.0004$. This value is computed by pooling the frames from all evaluated segments before estimating the generated and reference motion distributions. The effect of evaluation sample size on Fr\'echet distance is examined in Sec.~\ref{sec:supp_fd_sample_size}.

\begin{table*}[t]
\centering
\caption{Single-segment speech generation on Seamless Interaction. Mahjong results are reported as mean $\pm$ standard deviation over three generation seeds.}
\label{tab:supp_single_segment}
\small
\begin{tabular}{@{}lcccc@{}}
\toprule
\textbf{System} &
\textbf{WER (in \%) $\downarrow$} &
\textbf{UTMOS $\uparrow$} &
\textbf{NISQA $\uparrow$} &
\textbf{SpkSim $\uparrow$} \\
\midrule
Recorded speech
& 6.18 & 2.928 & 3.985 & 0.6917 \\
Mahjong
& $7.19\pm0.10$
& $3.051\pm0.003$
& $4.308\pm0.001$
& $0.6087\pm0.0004$ \\
\bottomrule
\end{tabular}
\end{table*}

\subsection{Long-Form Generation}
\label{sec:supp_longform}

\begin{figure*}[t]
\centering
\includegraphics[width=0.9\textwidth]{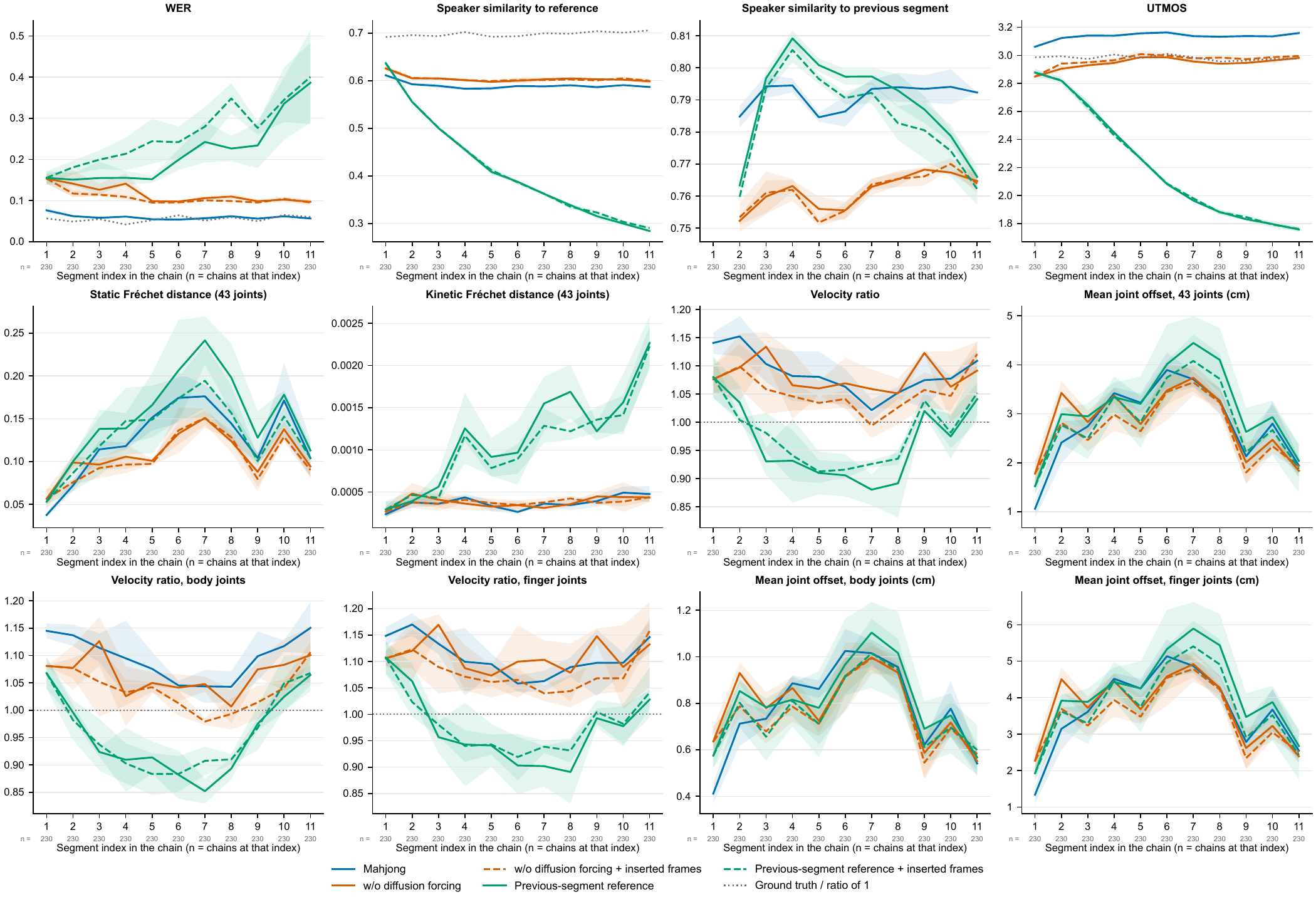}
\caption{Additional long-form generation results on Seamless Interaction across eleven target segments (230 samples). We report WER, speaker similarity to the fixed reference and preceding generated segment, UTMOS, static and kinetic Fr\'echet distances, velocity ratios, and mean joint offsets. Results are compared with the model trained without Diffusion Forcing and the model replacing the reference by the preceding segment. Variants with inserted junction frames are also shown. Shaded regions indicate the variability represented in the evaluation plots.}
\label{fig:supp_k11}
\end{figure*}

We further examine the stability of segment-by-segment autoregressive generation on Seamless Interaction. Figure~\ref{fig:supp_k11} presents detailed speech and gesture metrics across eleven generated segments, evaluated on the same 230 generation chains at every segment index.

\paragraph{Speech intelligibility and speaker consistency.}
Mahjong maintains low WER throughout the eleven generated segments, together with relatively stable UTMOS and speaker similarity. 
In contrast, the model using \textit{prev-seg ref.} exhibits progressive degradation in speech metrics.

The model \textit{w/o DF} exhibits more stable behavior than \textit{prev-seg ref.}, but consistently higher WER and lower UTMOS than Mahjong. 
These differences are particularly important for text-conditioned joint speech-and-gesture generation (TTSG), where accurately realizing the linguistic content of the input text is a fundamental requirement.

\paragraph{Gesture generation stability.}
We additionally examine gesture metrics for the 43 evaluated joints, with separate analyses of body and finger motion.

\textit{prev-seg ref.} show increasing kinetic Fr\'echet distance and a noticeable reduction in motion velocity over successive segments. In comparison, Mahjong and the model \textit{w/o DF} maintain more consistent motion dynamics.

The differences in gesture distribution metrics between Mahjong and the \textit{w/o DF} are less pronounced than those in speech quality. In some segments, the \textit{w/o DF} achieves comparable or lower static Fr\'echet distance. This suggests that the principal advantage of the proposed training and continuation scheme is not uniformly improved gesture distribution scores, but more reliable joint generation, particularly in terms of speech intelligibility.

\begin{figure*}[t]
\centering
\includegraphics[width=0.9\textwidth]{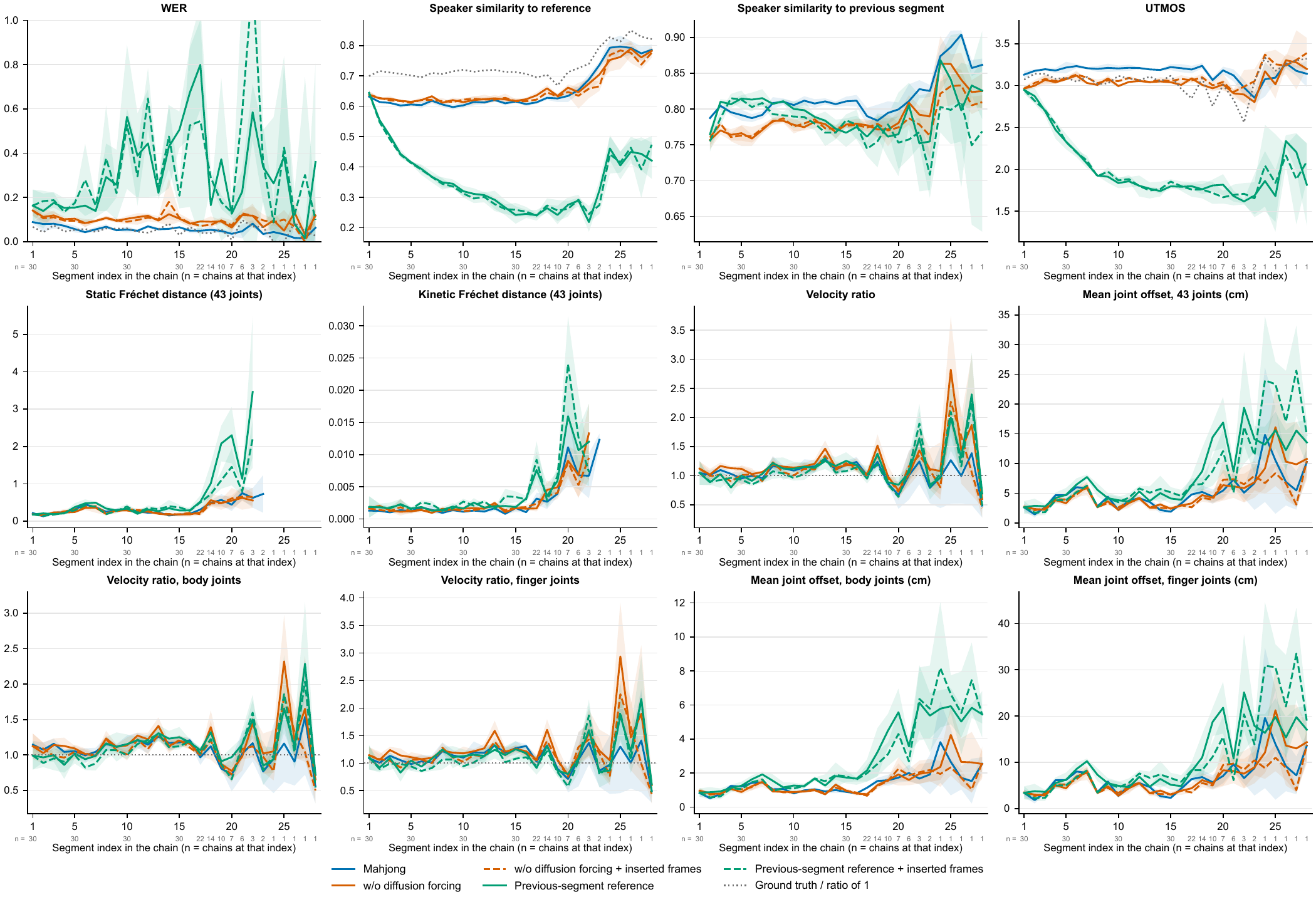}
\caption{The longest generation on Seamless Interaction. The evaluation comprises 30 samples with 16--28 target segments. Speech and gesture metrics are plotted against segment index, with the number of contributing chains indicated below the horizontal axes. Later indices have fewer observations and should be interpreted with caution, particularly for distribution-based metrics such as Fr\'echet distances.}
\label{fig:supp_long_chains}
\end{figure*}

\paragraph{Additional subjective realism evaluation.}
We further assess gesture realism on Seamless Interaction through a silent pairwise comparison between Mahjong-generated gestures and their corresponding ground-truth motion capture. Participants were asked, ``Which animated character gestures more like a real person?'' 
We randomly sample generated gesture segments from the first and second halves of long-form sequences containing more than seven segments. Each generated segment is compared against its corresponding ground-truth motion capture in a silent pairwise realism evaluation.

Across 673 judgments from 27 participants, Mahjong achieves an overall weighted preference rate (WPR) of 0.519 (95\% CI: [0.476, 0.563]). The preference rates are similarly close to chance level (0.5) for both the first half (0.522, 95\% CI: [0.469, 0.575]; 337 judgments) and the second half (0.516, 95\% CI: [0.454, 0.578]; 336 judgments).

These near-chance preference rates indicate that participants showed no clear preference between Mahjong-generated and ground-truth gestures in terms of perceived motion realism, regardless of whether the samples were drawn from the first or second half of the generated sequences. The similar results across both halves provide additional subjective evidence of stable gesture realism during long-form generation, although they do not establish perceptual equivalence or rule out smaller differences.

\subsection{Longest Generation on Seamless Interaction}
\label{sec:supp_extended_generation}
We additionally evaluate longer generation samples to investigate whether the observed stability extends beyond the durations considered in the main paper. This evaluation contains the longest 30 samples in terms of the segment count. The samples contain 16--28 segments, with ground-truth target durations ranging from 2.31 to 4.11 minutes. 19 samples have target durations of at least three minutes. 28 of these 30 samples rank within the top 30 by duration. \textit{The results are interpreted as exploratory evidence rather than definitive statistical estimates of stability at these durations.}

Figure~\ref{fig:supp_long_chains} reports speech and gesture quality in the successive segments, including comparisons with the body and the hand joints.

\paragraph{Speech stability.}
Mahjong maintains relatively low WER, stable speaker similarity, and consistently high UTMOS scores over the evaluated sequences. The model \textit{w/o DF} exhibits higher WER and somewhat lower UTMOS, although its speaker similarity to the reference remains comparatively stable.

In contrast, using \textit{prev-seg ref.} results in pronounced degradation.  
These results illustrate the difficulty of preserving voice characteristics and linguistic content when successive generations rely on previously synthesized segments (closer to autoregression).

\paragraph{Gesture stability.}
Gesture metrics show greater variability, particularly at later segment indices. Mahjong and the model \textit{w/o DF} exhibit broadly similar motion-distribution behavior over much of the evaluated range. \textit{Mahjong is even slightly better than \textit{w/o DF} in velocity ratio and kinetic FD.} The \textit{prev-seg ref.} shows larger deviations in static Fr\'echet distance and joint offsets toward the end of the sequences.

However, the number of contributing samples decreases substantially after the sixteenth segment. Because Fr\'echet distances are estimated from finite collections of motion frames, their values become increasingly sensitive to the number and distribution of evaluated segments \cite{chong2020effectively}. Consequently, an increase in Fr\'echet distance at the final segment indices does not, by itself, establish progressive motion degradation.

Taken together, the extended-generation results provide further evidence that Mahjong preserves speech intelligibility and speaker characteristics over multi-minute generation. The smaller number of longer sequences (only 30 available samples), however, limits the statistical conclusions that can be drawn about gesture stability at the longest durations. The attached long-form videos can provide qualitative information.

\begin{table*}[t]
\centering
\caption{Effect of evaluation sample size on static Fr\'echet distance (43 joints), measured using random subsets of Seamless Interaction segments. Each entry is the average over random subset draws. The full-set result additionally reports the mean over 3 generation seeds.}
\label{tab:supp_fd_sample_size}
\scriptsize
\setlength{\tabcolsep}{4pt}
\begin{tabular}{@{}lrrrrrrrrrr@{}}
\toprule
\textbf{\# Segments}
& 3 & 7 & 10 & 23 & 30 & 100 & 230 & 800 & 9,000 & 18,863 \\
\midrule
Generated vs. recorded
& 1.141 & 0.601 & 0.435 & 0.206 & 0.174
& 0.071 & 0.0453 & 0.0314 & 0.0270 & 0.0266 \\
Recorded vs. other recorded
& 1.679 & 0.858 & 0.665 & 0.275 & 0.203
& 0.070 & 0.0296 & 0.0083 & 0.0008 & -- \\
\bottomrule
\end{tabular}
\end{table*}



\begin{table*}[t]
\centering
\caption{Detailed speech-quality evaluation on BEAT2. NISQA overall and its four quality dimensions are produced by the multidimensional NISQA model. NISQA-TTS is a separate predictor of synthesized-speech naturalness and is not a component of NISQA overall. All metrics are higher-is-better. Mahjong results are mean $\pm$ standard deviation over five generation seeds.}
\label{tab:supp_nisqa}
\scriptsize
\setlength{\tabcolsep}{3pt}
\begin{tabular}{@{}llcccccc@{}}
\toprule
& &
\multicolumn{5}{c}{\textbf{NISQA}} &
\textbf{NISQA-TTS} \\
\cmidrule(lr){3-7}
\textbf{Setting} & \textbf{System} &
\textbf{Overall} &
\textbf{Noisiness} &
\textbf{Discontinuity} &
\textbf{Coloration} &
\textbf{Loudness} &
\textbf{Naturalness} \\
\midrule
\textit{other-ref.} & Recorded
& 4.4113 & 4.2987 & 4.5046 & 4.1936 & 4.4003 & 3.6712 \\
& Mahjong
& $4.6366\pm0.0050$
& $4.3978\pm0.0015$
& $4.6704\pm0.0056$
& $4.3664\pm0.0027$
& $4.5551\pm0.0025$
& $3.7957\pm0.0095$ \\
\midrule
\textit{conti.} & Recorded
& 4.4222 & 4.3092 & 4.5167 & 4.2006 & 4.4137 & 3.6758 \\
& Mahjong
& $4.6324\pm0.0027$
& $4.3918\pm0.0027$
& $4.6641\pm0.0030$
& $4.3633\pm0.0023$
& $4.5539\pm0.0011$
& $3.7643\pm0.0061$ \\
\bottomrule
\end{tabular}
\end{table*}

\subsection{Effect of Sample Size on Fr\'echet Distance}
\label{sec:supp_fd_sample_size}

Fr\'echet distances are estimated by fitting Gaussian distributions to finite sets of generated and reference features. Previous work has shown that the conventional Fr\'echet Inception Distance (FID) estimator exhibits sample-size-dependent bias \cite{chong2020effectively}. Our static Fr\'echet distance uses the same Gaussian-based formulation applied to 3D joint-position features, making finite-sample effects relevant to our evaluation.

To examine this effect empirically, we randomly sample subsets of different sizes from the 18,863 single-segment evaluations on Seamless Interaction test set. For each subset, we compute the static Fr\'echet distance over 43 joints between generated and corresponding recorded motion. As a control, we also compute the distance between two disjoint subsets of recorded motion.

Table~\ref{tab:supp_fd_sample_size} shows that the estimated distances increase substantially as the number of evaluated segments decreases. For example, the generated-to-reference distance increases from 0.0270 with 9,000 segments to 0.174 with 30 segments and 1.141 with only three segments. A similar effect is observed when comparing two disjoint subsets of recorded motion, where the distance increases from 0.0008 with 9,000 segments to 0.203 with 30 segments.

These observations demonstrate that small evaluation sets can produce large Fr\'echet distances even when both sets contain real motion. The effect is particularly relevant to our extended long-form evaluation, where fewer generation chains contribute to later segment indices. Furthermore, temporal correlations between neighboring motion frames reduce the effective number of independent observations.

We therefore interpret changes in Fr\'echet distance together with speech quality, speaker similarity, and motion-dynamics metrics, rather than treating increases at later segment indices as conclusive evidence of generation degradation.

\subsection{Additional Speech Quality Analysis on BEAT2}
\label{sec:supp_speech_quality}
We further examine speech quality using the multidimensional NISQA predictions \cite{nisqa}, including overall quality, noisiness, discontinuity, coloration, and loudness. We additionally report NISQA-TTS, a separate model that estimates the naturalness of synthesized speech rather than a component of the multidimensional NISQA overall score.

\begin{table*}[t]
\centering
\caption{Gesture evaluation on BEAT2 using the joints selected by Gelina \cite{gelina}. Hand, jaw, and eye rotations are zeroed for all systems and motion-capture reference sequences before evaluation. Gelina results are reported over five generation seeds, using successfully completed recordings only.}
\label{tab:supp_gelina_joints}
\small
\setlength{\tabcolsep}{5pt}
\begin{tabular}{@{}lrrrrrr@{}}
\toprule
\textbf{Method} &
\textbf{\# Rec.} &
\textbf{FGD $\downarrow$} &
\textbf{BA $\rightarrow$} &
\textbf{Div. (L1) $\rightarrow$} &
\textbf{SRGR $\uparrow$} &
\textbf{FID$_g$ $\downarrow$} \\
\midrule
Motion capture
& 265 & 0.0000 & 0.6450 & 8.302 & 1.0000 & -- \\
\midrule
AMUSE
& 265 & 0.2771 & 0.7568 & 9.663 & 0.3932 & 0.2328 \\
ConvoFusion
& 265 & 0.2012 & 0.6107 & 9.054 & 0.4469 & 0.2070 \\
DiffuseStyleGesture
& 265 & 3.1790 & 0.6084 & 9.797 & 0.3116 & 3.5330 \\
HoloGest
& 265 & 0.1428 & 0.5389 & \textbf{7.820} & 0.4678 & 0.2223 \\
RAG-Gesture
& 265 & 0.1667 & 0.6480 & 10.260 & 0.4258 & 0.1388 \\
Seamless
& 265 & 2.1090 & 0.6258 & 6.999 & 0.3477 & 1.9020 \\
SemanticGesticulator
& 265 & 0.1514 & 0.6811 & 11.150 & 0.3966 & 0.2247 \\
\midrule
Gelina (\textit{conti.})
& 187--202
& 0.1893
& 0.6743
& 9.287
& 0.4869
& 0.1947 \\
\midrule
Mahjong (\textit{other-ref.})
& 265 & 0.0556 & 0.6416 & 7.108 & 0.4632 & 0.0584 \\
Mahjong (\textit{conti.})
& 265 & \textbf{0.0377} & \textbf{0.6464} & 7.305
& \textbf{0.5779} & \textbf{0.0391} \\
\bottomrule
\end{tabular}
\end{table*}

Table~\ref{tab:supp_nisqa} presents the results on BEAT2 under both reference-selection settings. Mahjong obtains similar predicted speech-quality scores under \textit{other-ref.} and \textit{conti.}, with NISQA overall scores of 4.637 and 4.632, respectively. The corresponding NISQA-TTS scores are 3.796 and 3.764. The best WER and NISQA-TTS score (for English recordings) of DualTrack \cite{dualtrack} is reported as 2.89 and 3.847 respectively (our \textit{other-ref.} are 3.07 and 3.79). 
Note that DualTrack \cite{dualtrack} selects 22 recordings and its text-to-speech (TTS) backbone is based on Qwen3-TTS-12Hz-0.6B-Base. 
Mahjong totally has around 0.4B parameters (including the pretrained Mimi codec \cite{moshi} and pretrained ReDimNet-M \cite{redimnet}) and evaluates all the recordings in the BEAT2 English test set.

\begin{figure*}[t]
    \centering
    \includegraphics[width=0.92\textwidth]{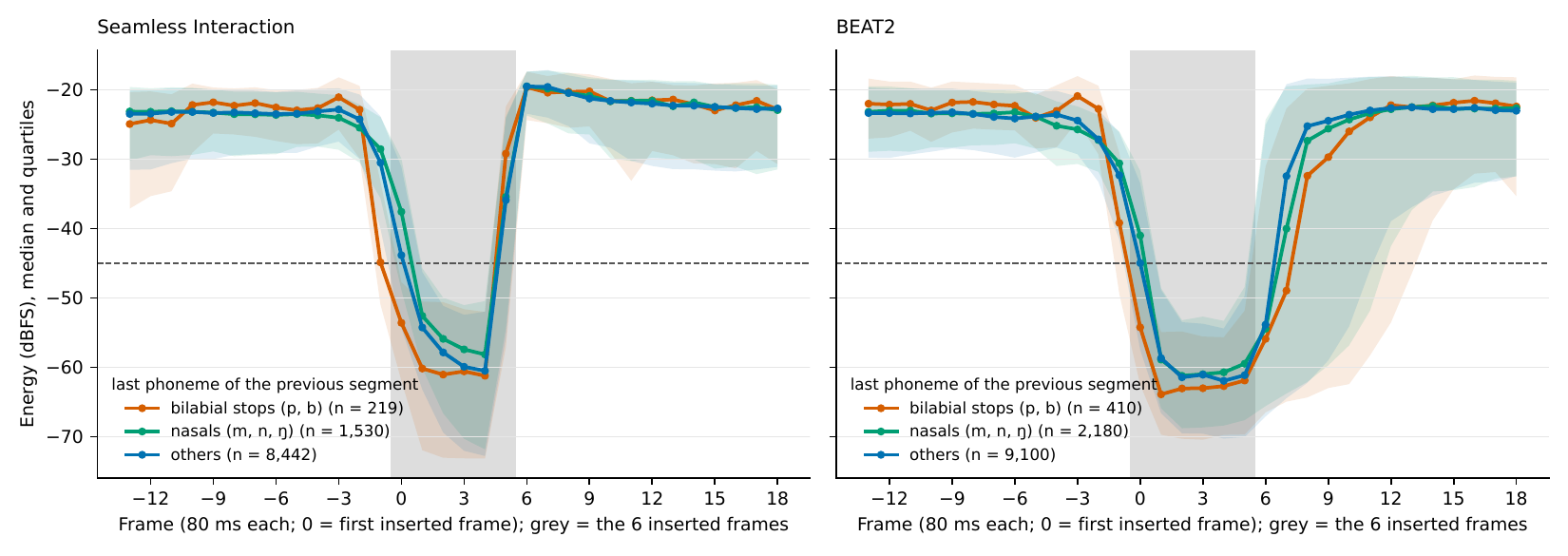}
    \caption{
    Frame-wise speech energy around six-frame generated junctions on Seamless Interaction (left) and BEAT2 (right), grouped by the final phoneme of the preceding segment.
    We distinguish bilabial stops, nasals, and all remaining phonemes.
    Curves indicate median energy. Shaded regions show the interquartile ranges.
    The gray region marks the six generated junction frames (0.48~s), with frame 0 denoting the first inserted frame.
    }
    \label{fig:supp_junction_last_phoneme}
\end{figure*}

\begin{figure*}[t]
    \centering
    \includegraphics[width=0.92\textwidth]{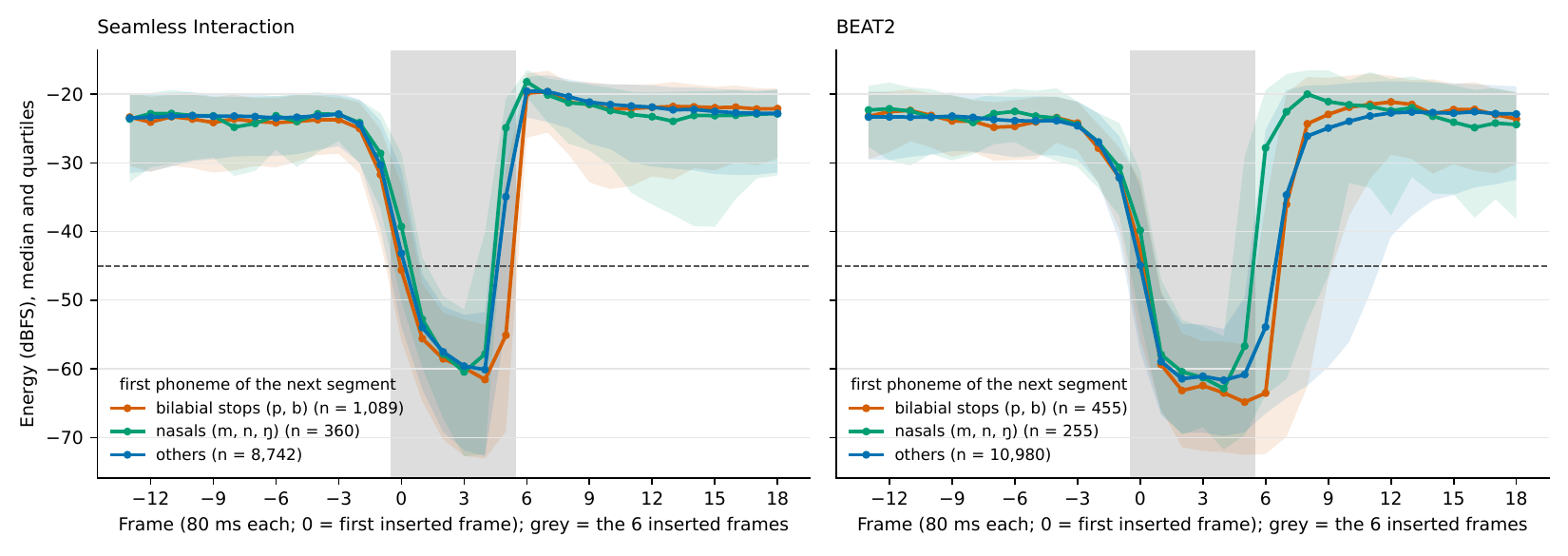}
    \caption{
    Frame-wise speech energy around six-frame generated junctions on Seamless Interaction (left) and BEAT2 (right), grouped by the initial phoneme of the following segment.
    We distinguish bilabial stops, nasals, and all remaining phonemes.
    Curves indicate median energy. Shaded regions show the interquartile ranges.
    The gray region marks the six generated junction frames (0.48~s), with frame 0 denoting the first inserted frame.
    }
    \label{fig:supp_junction_first_phoneme}
\end{figure*}

\begin{figure}[t]
\centering
\includegraphics[width=0.8\linewidth]{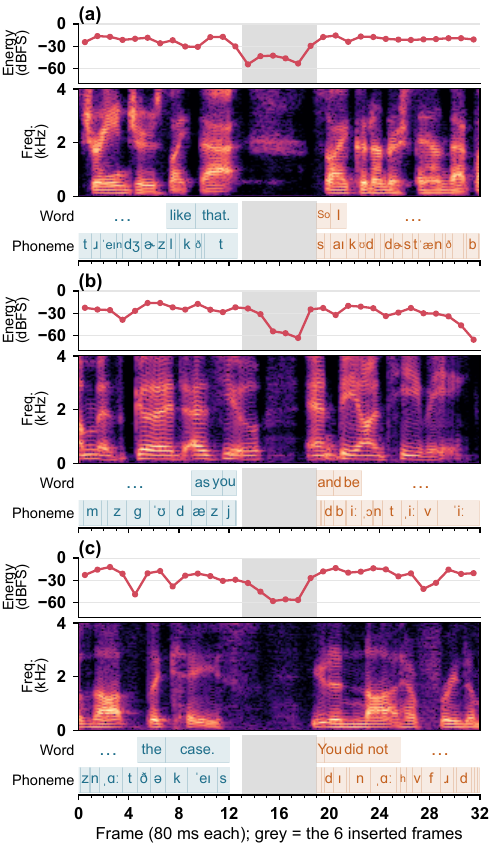}
\caption{
Examples of acoustic behavior across generated six-frame junctions on Seamless Interaction.
The gray region marks the six inserted frames.
(a) An inhalation-like sound is audible within the junction between ``... like that.'' and ``So I could ...''.
(b) The junction between ``... as good as you'' and ``and be on TV'' contains the ending of ``you'' in its initial frames and the onset of ``and'' in its final frame.
(c) The junction between ``... was not the case.'' and ``You did not ...'' similarly contains acoustic material from the ending of ``case'' and the beginning of ``You''.
}
\label{fig:supp_junction_examples}
\end{figure}

\subsection{Additional Whole-Recording Comparisons on BEAT2}
\label{sec:supp_whole_recording}
\paragraph{Evaluation with restricted joint coverage.}
Gelina \cite{gelina} does not generate finger motion. For its full-body evaluation, the missing finger rotations are represented by a fixed hand pose. To examine how joint coverage affects the reported gesture metrics, we additionally evaluate the systems using only the joints predicted by Gelina.

We set the hand, jaw, and eye rotations to zero for all systems and the motion-capture reference before applying the GENEA evaluation pipeline. The inputs retain the required full-body tensor structure, but the corresponding joints no longer contribute variable motion. 

Table~\ref{tab:supp_gelina_joints} reports the resulting metrics. Mahjong still outperforms Gelina. Beat Alignment (BA) remains unchanged because its computation uses only 13 upper-body joints, excluding the hand, jaw, and eye joints affected by the restricted representation.

\paragraph{Generation completion.} 
As mentioned in the main paper and Gelina \cite{gelina}, Gelina \cite{gelina} generates speech and gesture based on \textit{conti.} setting.
Since Gelina is an autoregressive setup, the model generates \textit{EOS} tokens before finishing generating the corresponding speech to the transcript. 
However, Mahjong never fails to generate the whole recordings. 
Under our transcript-based segmentation, Gelina fails to generate for 71--92 of the 1,301 target segments per sampling seed, corresponding to an average failure rate of 6.3\% across five seeds. 
Therefore, only 187--202 of the 265 test recordings are completed successfully per seed. We exclude incomplete recordings when computing Gelina's whole-recording gesture metrics. 

Note that in the whole-recording comparison on BEAT2, for \textit{conti.} setting, we eliminate the first segment (since it is the reference segment from the dataset) from the evaluation process.

\subsection{Additional Segment-Boundary Analysis}
\label{sec:supp_boundary_results}
\paragraph{Generated junction behavior.}
The six-frame junction analyses consider only boundaries where junction frames are inserted, excluding length-constrained within-sentence splits.
As described in Sec.~\ref{subsec:preprocessing}, transcript segmentation generally follows sentence boundaries and pauses, including inter-word pauses longer than 1.5 seconds.
Although not every ordinary boundary corresponds to such a long pause, these segmentation rules favor transitions between utterances.
Furthermore, no explicit phoneme onsets are assigned to the six junction frames.
These frames are intended to provide natural transitions between neighboring segments, without introducing additional spoken content.

We analyze 10,191 six-frame junctions from Seamless Interaction (three generation seeds) and 11,690 from BEAT2 (five seeds).
Figures~\ref{fig:supp_junction_last_phoneme} and~\ref{fig:supp_junction_first_phoneme} show the frame-wise speech energy grouped separately by the final phoneme of the preceding segment and the initial phoneme of the following segment.
We distinguish three phoneme categories: bilabial stops, nasals, and all remaining phonemes.

Across both datasets, the central junction frames exhibit consistently low energy across all phoneme categories, indicating predominantly near-silent transitions.
However, the energy transitions near the junction boundaries vary with the neighboring phoneme categories.

When grouped by the final phoneme of the preceding segment, junctions following bilabial stops generally show an earlier decrease in energy, particularly on BEAT2.
When grouped by the initial phoneme of the following segment, junctions preceding bilabial stops exhibit a later rise in energy, whereas those preceding nasals tend to recover earlier.
This distinction is particularly pronounced on Seamless Interaction and is also observed around the beginning of the following segment on BEAT2.
The former pattern is consistent with example (b) in Fig.~3 of the main paper, where the junction remains quiet before the initial /b/ in ``But''.

These observations suggest that Mahjong generates predominantly low-energy junctions with transitions that vary according to the neighboring phonetic context, rather than simply inserting a fixed silent interval.
While these energy patterns do not establish perceptual naturalness, the accompanying audio examples provide complementary qualitative evidence.

Figure~\ref{fig:supp_junction_examples} presents three additional examples of acoustic behavior. In example (a), an audible inhalation-like sound occurs within the junction. In examples (b) and (c), the initial junction frames contain audible continuations of the preceding words, while the final frame contains the beginning of the following word. These transitions are consistent with the surrounding phonetic context, despite the absence of explicitly assigned phoneme onsets within the junction frames.

Overall, these results show that Mahjong generally generates near-silent intervals between speech segments, while allowing acoustic transitions consistent with the surrounding phonetic context. Although frame-wise energy alone cannot establish the perceptual naturalness of these transitions, the accompanying audio examples provide further qualitative evidence. Small alignment offsets between latent frames and decoded waveforms may also affect the precise timing of the observed acoustic events.

\paragraph{Gesture continuity.}
Beyond the 43-joint Peak Jerk (PJ) results reported in the main paper, we evaluate boundary smoothness using both 13 torso-and-arm joints and the full set of 43 upper-body joints, including fingers.

Table~\ref{tab:supp_boundary_pj} reports PJ at generated boundaries, after removing the six junction frames, and at within-segment locations. On Seamless Interaction, retaining the generated junction frames reduces 43-joint boundary PJ from 0.5249 to 0.1226. On BEAT2 under the \textit{conti.} setting, the corresponding reduction is from 0.5070 to 0.1260.

A similar reduction is observed when only the 13 torso-and-arm joints are considered, indicating that the effect is not restricted to finger motion. The boundary PJ remains above the corresponding within-segment level, however, indicating that the transitions are smoother and can mitigate discontinuities.

\begin{table*}[t]
\centering
\caption{Additional Peak Jerk (PJ) analysis at segment boundaries. We report PJ using 13 torso-and-arm joints and 43 upper-body joints. ``w/o junction'' denotes direct concatenation of adjacent generated segments after removing the six junction frames. Ground-truth rows use contiguous reference boundaries and are provided as separate reference conditions.}
\label{tab:supp_boundary_pj}
\small
\begin{tabular}{@{}llcc@{}}
\toprule
\textbf{Dataset} & \textbf{Condition} &
\textbf{PJ (13 joints) $\downarrow$} &
\textbf{PJ (43 joints) $\downarrow$} \\
\midrule
\multirow{4}{*}{Seamless Interaction}
& Mahjong, w/ junction  & 0.0695 & 0.1226 \\
& Mahjong, w/o junction  & 0.2995 & 0.5249 \\
& Mahjong, within segment & 0.0372 & 0.0761 \\
& Ground truth, boundary & 0.0320 & 0.0808 \\
\midrule
\multirow{5}{*}{BEAT2}
& Mahjong (\textit{conti.}), w/ junction & 0.0805 & 0.1260 \\
& Mahjong (\textit{conti.}), w/o junction & 0.3251 & 0.5070 \\
& Mahjong (\textit{conti.}), within segment & 0.0297 & 0.0565 \\
& Gelina (\textit{conti.}), direct concatenation & 0.6463 & 0.9269 \\
& Ground truth, boundary & 0.0290 & 0.0595 \\
\bottomrule
\end{tabular}
\end{table*}

\paragraph{Subjective boundary evaluation.}
We further assess the perceptual realism of generated segment boundaries through a silent pairwise comparison between generated junctions and corresponding continuous ground-truth motion. Across 599 judgments from 30 raters, Mahjong's generation was judged to be the continuous clips with a weighted preference rate (WPR) of 0.542 (95\% CI: [0.486, 0.596]).

The preference rate is relatively close to chance level (0.5), and its confidence interval includes 0.5, indicating no clear perceptual preference between generated junctions and ground-truth motion under this evaluation. Together with the objective continuity metrics, these results provide further evidence that the generated junctions can produce perceptually plausible motion transitions, although they do not establish perceptual equivalence to continuous ground-truth motion.

\subsection{Additional Reference-Conditioned Imitation Results}
\label{sec:supp_imitation_results}
\begin{table*}[t]
\centering
\caption{Reference-segment-based gesture-style feature distance (SFD; lower is better), adapted from \cite{personagesture}. ``No gesture ref.'' denotes a model without gesture-reference conditioning but with speech-reference conditioning retained. ``Swapped'' evaluates the same generated motion against a reference from a different speaker, without changing the generation. GT denotes ground-truth target gestures, evaluated against either their assigned reference (matched) or a different-speaker reference (swapped). Mahjong results are reported as mean $\pm$ standard deviation over three seeds for Seamless Interaction and five seeds for BEAT2.}
\label{tab:supp_sfd}
\scriptsize
\setlength{\tabcolsep}{4pt}
\begin{tabular}{@{}lcccccc@{}}
\toprule
\textbf{Dataset / setting} &
\textbf{\# samples / segs.} &
\textbf{Mahjong $\downarrow$} &
\textbf{No gesture ref. $\downarrow$} &
\textbf{Swapped $\downarrow$} &
\textbf{GT matched $\downarrow$} &
\textbf{GT swapped $\downarrow$} \\
\midrule
Seamless \textit{improvised}
& 293 / 2,451
& $3.694\pm0.031$
& $4.475\pm0.005$
& $4.679\pm0.026$
& 4.161 & 4.970 \\
Seamless \textit{naturalistic}
& 408 / 3,376
& $3.751\pm0.018$
& $4.715\pm0.024$
& $5.429\pm0.019$
& 4.331 & 5.632 \\
Seamless \textit{combined}
& 701 / 5,827
& $3.727\pm0.006$
& $4.614\pm0.013$
& $5.114\pm0.022$
& 4.260 & 5.354 \\
\midrule
BEAT2 (\textit{other-ref.})
& 265 / 1,589
& $3.859\pm0.023$
& $7.568\pm0.044$
& $8.249\pm0.038$
& 4.592 & 8.656 \\
BEAT2 (\textit{conti.})
& 261 / 1,301
& $3.794\pm0.029$
& $7.564\pm0.027$
& $8.926\pm0.020$
& 4.011 & 9.428 \\
\bottomrule
\end{tabular}
\end{table*}

\paragraph{Gesture-style similarity.}
We further analyze reference-conditioned gesture-style imitation using Style Feature Distance (SFD) as described in Sec.~\ref{sec:eval metrics and protocols}. 
The original SFD \cite{personagesture} evaluates gesture style relative to the speaker-level style profile. However, our adaptation compares generated gestures directly with the reference segment provided to the model. 
This allows us to evaluate similarity to the supplied gesture style without assuming that all segments from the same speaker share a single representative style. 
SFD measures similarity in selected motion-style characteristics rather than requiring the generated motion to reproduce the reference gestures exactly.

Table~\ref{tab:supp_sfd} reports results separately for the Seamless Interaction subsets and the two BEAT2 reference-selection settings. We compare Mahjong with a model trained without gesture-reference conditioning while retaining speech-reference conditioning. We also evaluate the same generated motion against a reference from a different speaker (swapped), without changing the generation itself. As additional controls, we compute SFD between ground-truth target gestures and both their assigned references and different-speaker references.
Note that in \textit{conti.} setting, there are 4 references shorther than 5 seconds, for SFD evaluation, we eliminate these recordings from the BEAT2 test set (resulting in 261 recordings). 
For the whole-recording comparisons under GENEA protocol \cite{genea} (described in Sec. \ref{sec:supp_whole_recording}), we still keep the corresponding 4 recordings (their references shorter than 5 seconds). 

On Seamless Interaction, Mahjong achieves SFD values of 3.694 and 3.751 on \textit{improvised} and \textit{naturalistic}, respectively, compared with 4.475 and 4.715 for the model without gesture-reference conditioning. Similar improvements are observed on BEAT2 under both \textit{other-ref.} (3.859 vs.\ 7.568) and \textit{conti.} (3.794 vs.\ 7.564).

Evaluating Mahjong's generated gestures against references from different speakers consistently increases SFD across all settings. The same trend is observed for ground-truth gestures, whose SFD also increases when evaluated against different-speaker references. These results indicate that Mahjong generates motion whose measured style characteristics are closer to the supplied reference than to unrelated references, and that gesture-reference conditioning contributes substantially to this similarity. 

\begin{figure*}[t]
\centering
\includegraphics[width=0.8\textwidth]{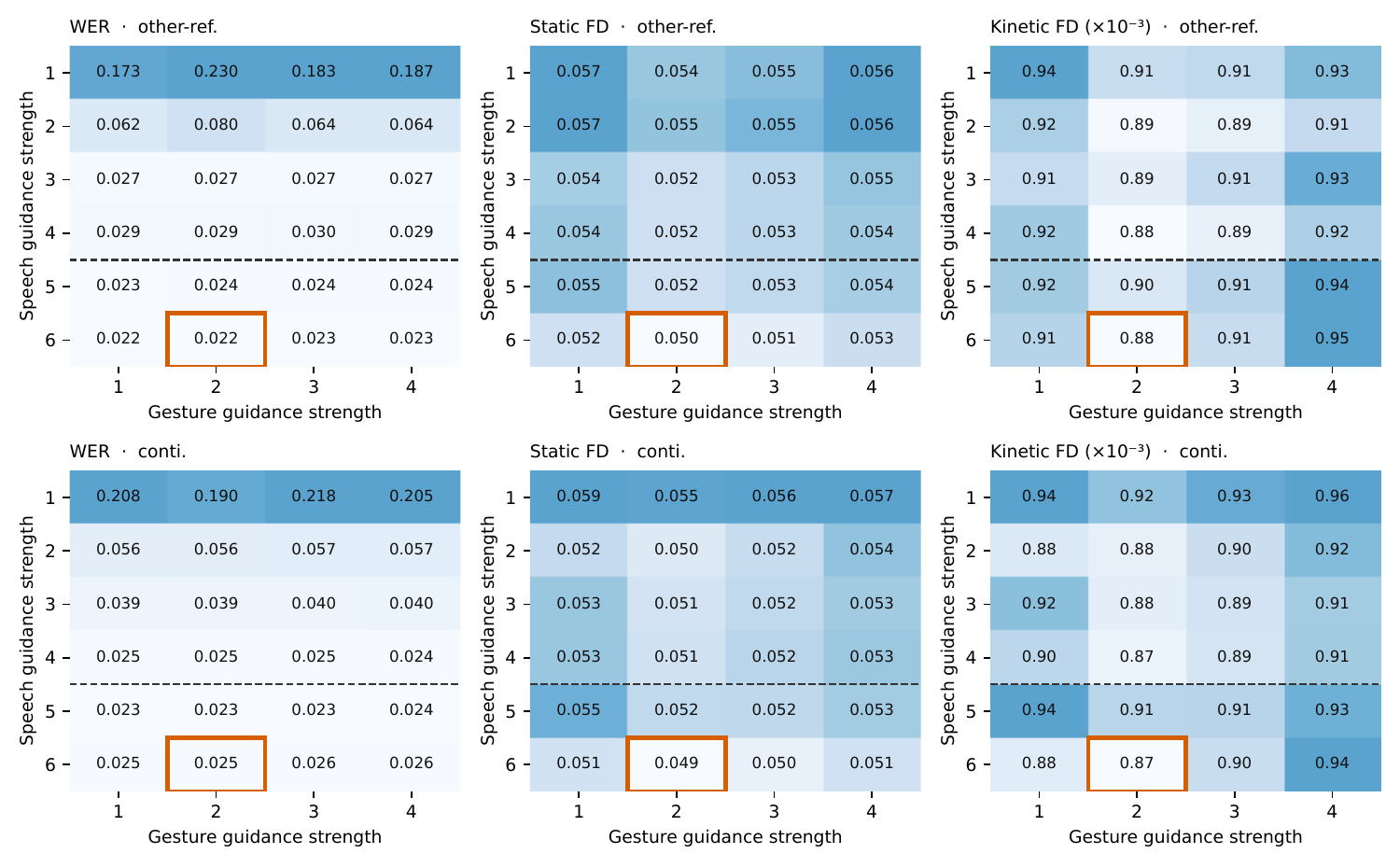}
\caption{Ablation of speech and gesture guidance strengths on the BEAT2 development set. We report WER, static Fr\'echet distance (FD), and kinetic FD under the \textit{other-ref.} (top) and \textit{conti.} (bottom) settings. Lower values are better for all three metrics. Orange boxes indicate the selected configuration (speech guidance 6, gesture guidance 2).}
\label{fig:supp_cfg_ablation}
\end{figure*}

\section{Additional Ablations}
\paragraph{Conditional and unconditional views.}
We investigate the effects of retaining different conditioning information in the unconditional view on the Seamless Interaction development set. Starting from the same pretrained checkpoint (only trained on Seamless Interaction), we compare three variants fine-tuned for an additional 60,000 steps: a baseline that removes text, speaker, reference, and historical conditioning from the unconditional view; a variant that keeps phoneme conditioning; and a variant that keeps lightly noised historical context.

Retaining historical context substantially improves kinetic FD compared with the baseline (1.01 vs.\ 1.44 on \textit{improvised}, and 2.26 vs.\ 3.65 on \textit{naturalistic}, in units of $10^{-3}$), while bringing the motion velocity ratio closer to 1 (1.02 vs.\ 0.95 and 0.97 vs.\ 0.88, respectively). WER also improves slightly, whereas static FD is somewhat higher. In contrast, retaining phoneme conditioning leads to substantially worse WER (up to 0.4), kinetic FD (4 times larger), and motion velocity ratios (down to 0.58) on both subsets.

These results support retaining lightly noised historical context, but not phoneme conditioning, in the unconditional view. We therefore adopt this configuration in the final model.

\begin{figure*}[t]
    \centering
    \includegraphics[width=\textwidth]{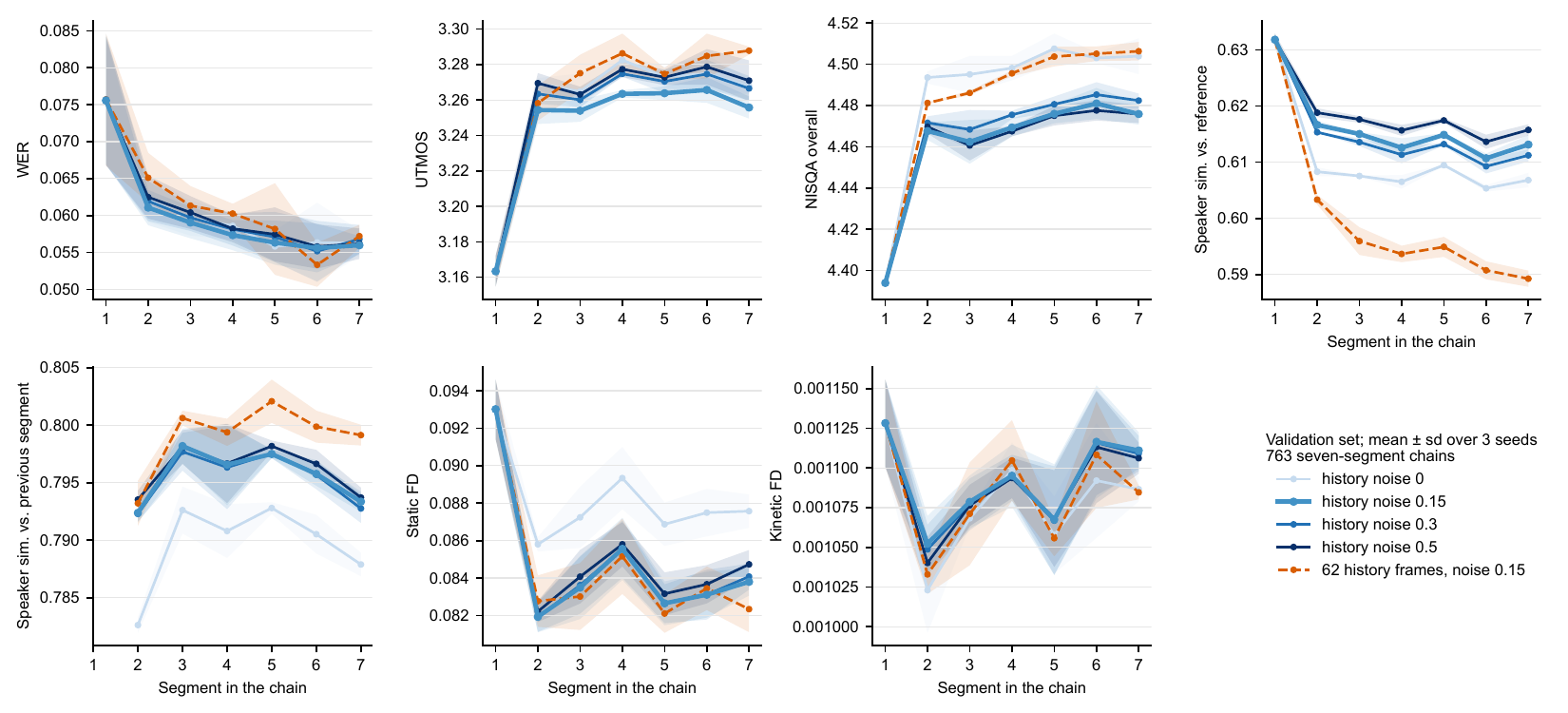}
    \caption{
    Historical noise level and history length on the Seamless Interaction validation set.
    We evaluate 763 seven-segment generation chains, reporting per-segment speech and gesture metrics as mean $\pm$ standard deviation over three generation seeds.
    We vary the inference-time historical noise level $t_H \in \{0, 0.15, 0.3, 0.5\}$ with a fixed 26-frame history, and additionally evaluate a 62-frame history at $t_H=0.15$.
    All configurations use the same trained Mahjong model.
    }
    \label{fig:history_noise_per_segment}
\end{figure*}

\begin{figure*}[t]
    \centering
    \includegraphics[width=0.92\textwidth]{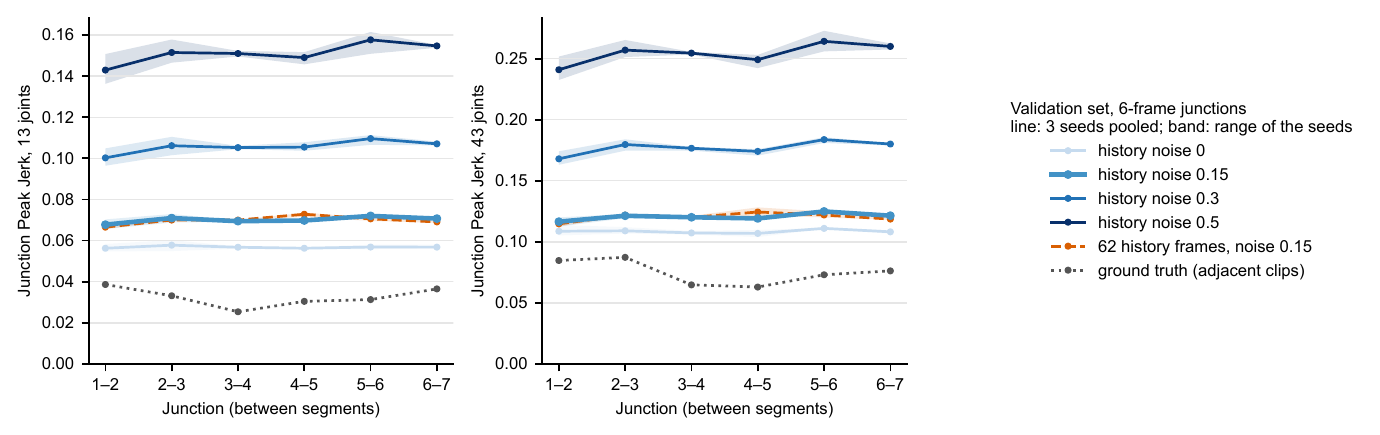}
    \caption{
    Historical noise level and history length on gesture continuity at segment boundaries (validation set).
    Junction Peak Jerk is evaluated using 13 torso-and-arm joints (left) and 43 upper-body joints including fingers (right), across six successive segment boundaries.
    The evaluation covers 6,771 six-frame junctions from the Seamless Interaction validation set across three generation seeds.
    Solid and dashed curves show the evaluated generation configurations; shaded regions indicate the range across seeds.
    Higher historical noise levels lead to increased boundary Peak Jerk, particularly at $t_H=0.3$ and $0.5$.
    }
    \label{fig:history_noise_junction_jerk}
\end{figure*}

\paragraph{Historical noise level.}
We examine different historical noise level $t_H \in \{0, 0.15, 0.3, 0.5\}$ during generation, keeping the trained model and the 26-frame history length fixed.
Figures~\ref{fig:history_noise_per_segment} and~\ref{fig:history_noise_junction_jerk} show the per-segment generation quality and boundary Peak Jerk, respectively, on 763 seven-segment chains from the Seamless Interaction validation set.
The aggregate results reported below are averaged over three generation seeds.
Speech intelligibility and quality remain relatively stable across noise levels (WER: 0.0600--0.0608; UTMOS: 3.246--3.257).
Compared with $t_H=0$, using $t_H=0.15$ has higher speaker similarity to the reference (0.6164 vs.\ 0.6108) and lower static Fr\'echet distance (0.0848 vs.\ 0.0882), although junction Peak Jerk increases from 0.0568 to 0.0701 (13 joints).
Increasing $t_H$ to 0.3 or 0.5 brings higher junction Peak Jerk to 0.1056 and 0.1511 (13 joints), respectively.
$t_H=0.15$ performs the lowest WER and static FD.
We therefore select $t_H=0.15$ as a compromise between speaker consistency, gesture quality, and boundary smoothness.

\paragraph{History length.}
With $t_H=0.15$, we compare historical context lengths of 26 and 62 frames, as also shown in Figures~\ref{fig:history_noise_per_segment} and~\ref{fig:history_noise_junction_jerk}.
Using 26 frames reduces WER from 0.0615 to 0.0600 and improves speaker similarity to the reference from 0.6000 to 0.6164, averaged over three generation seeds.
The longer history yields slightly higher UTMOS (3.261 vs.\ 3.246) and similarity between adjacent segments (0.7991 vs.\ 0.7956), while static Fr\'echet distance and junction Peak Jerk remain nearly unchanged.
The shorter history also reduces the total input sequence length: for a typical 10-second target, the clean reference, history, and target comprise approximately 214 frames per modality with 26-frame history, compared with 250 frames using 62-frame history, excluding additional junction frames.
We therefore adopt the 26-frame history to favor speech intelligibility, reference-speaker consistency, and computational efficiency without substantially affecting gesture distribution or boundary smoothness.

\paragraph{Guidance strengths.}
We investigate the effects of speech and gesture guidance strengths on the BEAT2 development set, as shown in Fig.~\ref{fig:supp_cfg_ablation}. We vary the speech guidance strength from 1 to 6 and the gesture guidance strength from 1 to 4, evaluating WER, static FD, and kinetic FD under both reference-selection settings.

Increasing speech guidance substantially reduces WER, particularly when increasing its strength from 1 to 3, while gesture guidance has a relatively small effect on WER at higher speech guidance strengths. Gesture guidance strength 2 generally yields lower static and kinetic FD than the other evaluated values, although the differences are relatively small.

Based on these results, we select a speech guidance strength of 6 and a gesture guidance strength of 2 for the final model. This configuration achieves low WER and favorable gesture quality under both reference-selection settings, providing a practical balance between speech intelligibility and gesture generation quality.

\section{Importance of Diffusion Forcing for TTSG.}
Comparing with the variant model with out Diffusion Forcing (w/o DF), we decide to select the Diffusion Forcing-based model as the final version of Mahjong because speech intelligibility is essential for communicating the linguistic information specified by the input text. 
Mahjong has lower WER and higher speaker similarities than the variant w/o DF. 
\textit{The variant w/o DF that generates plausible gestures but generates rather more pronunciation errors, omissions, or word substitutions, it fails to achieve the goal of text-conditioned joint generation.}

The proposed three-tier noise-schedule schema maintains a fixed clean reference while incorporating lightly noised historical context. The comparison with the model \textit{w/o DF} indicates that this formulation is especially beneficial for maintaining speech quality. Since the compared models also differ in how historical frames are supervised, these results should be interpreted as an evaluation of the overall training and continuation formulation rather than an isolated test of the history noise level.

\section{Limitations}
\label{sec:supp_limitations}
Although Mahjong enables long-form joint speech-and-gesture generation, there are several limitations.

\paragraph{Duration modeling and temporal accuracy.}
Our phoneme-duration model does not perfectly reproduce the timing obtained from forced alignment. As shown in Sec.~\ref{sec:supp_duration_eval}, the median predicted-to-aligned total-duration ratio is 0.942, indicating a tendency to underestimate segment duration. This discrepancy is particularly pronounced for long phoneme durations, especially word-final phonemes that may incorporate subsequent pauses. Our onset-to-onset duration representation may contribute to this difficulty, although its effect has not been isolated through controlled experiments.

To facilitate transitions between generated segments, Mahjong inserts six text-free junction frames (0.48 seconds), which can accommodate pauses and other acoustic transitions. However, these junction frames do not directly correct the predicted phoneme durations or accumulated onset-time differences within segments. More accurate duration and pause modeling remains an important direction for future work.

\paragraph{Motion representation and data quality.}
Gesture generation is limited by the quality and coverage of the training data. In particular, the reconstructed motion in Seamless Interaction contains occasional artifacts and inaccuracies, especially in the lower body. Although we introduce motion-quality indicators during training, these do not guarantee artifact-free generation. Consequently, our main gesture evaluations on Seamless Interaction focus on 43 upper-body joints. The model also does not explicitly represent facial expressions or gaze, which are also important components of human multimodal communication.

\paragraph{Generalization and long-form evaluation.}
The availability of high-quality, temporally aligned speech-and-gesture data remains a major limitation for joint generation. Although we combine and carefully preprocess Seamless Interaction and BEAT2 to make effective use of the available paired data, our training and evaluation are still limited to English and the interaction settings represented in these datasets. Generalization to other languages, conversational contexts, and gesture styles remains to be investigated.

While our experiments demonstrate stable generation across successive segments, there is a relatively small number of recordings that are available for evaluating sequences exceeding three minutes (due to data limitation). Furthermore, Fr\'echet distance estimates are subject to finite-sample bias \cite{chong2020effectively}, as also demonstrated by our random-subset analysis in Sec.~\ref{sec:supp_fd_sample_size}. Since fewer sequences contribute to later segment indices, these estimates alone cannot establish whether gesture quality remains unchanged at substantially longer durations.

Finally, Mahjong generates speech and gestures from predetermined text and does not explicitly model communicative intent, dialogue context, or the flexible distribution of meaning across modalities. Extending the framework toward more semantically controllable and interactive multimodal generation is an important direction for future work.

\begin{figure*}[t]
\centering
\includegraphics[width=\textwidth]{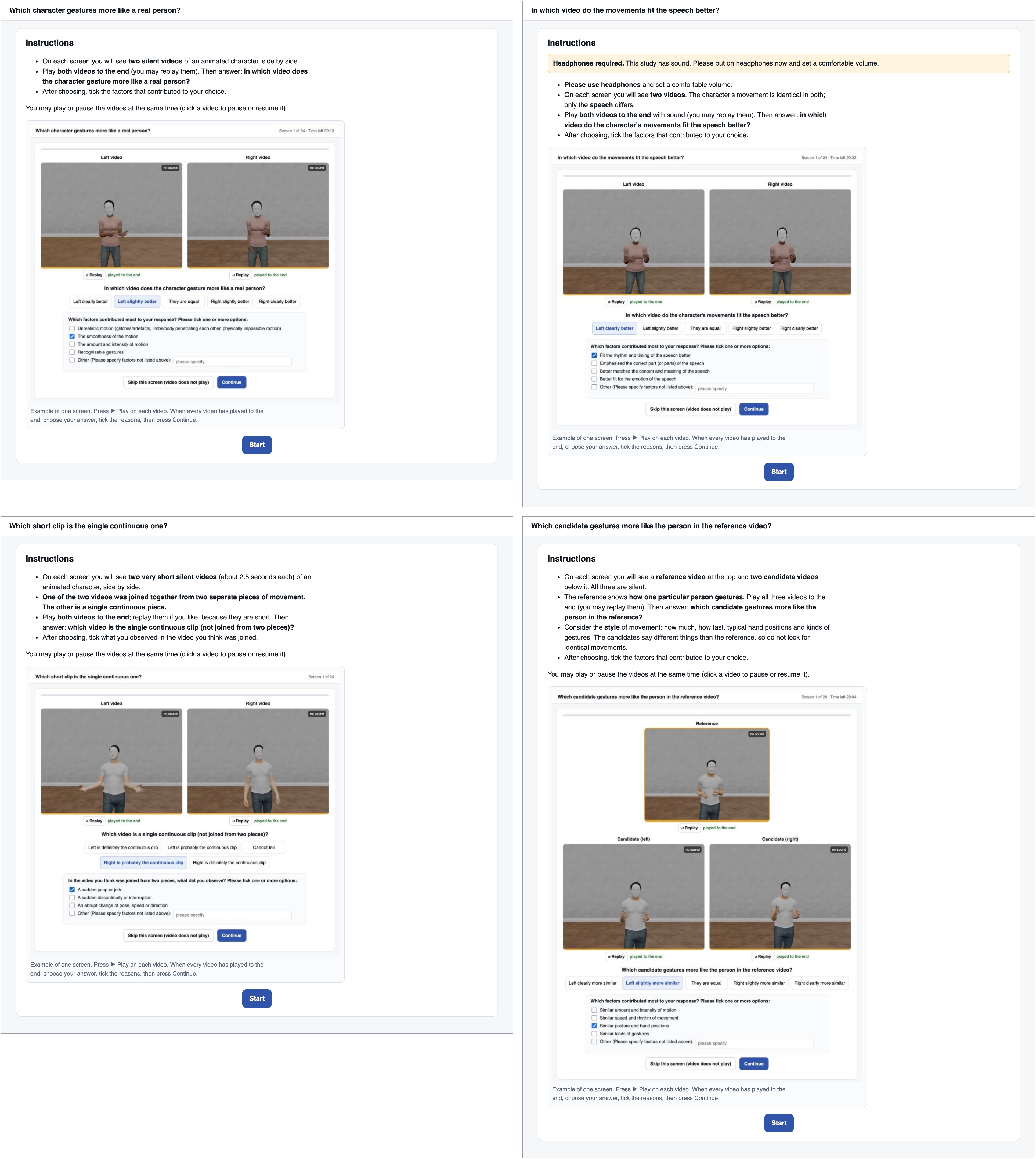}
\caption{
Instructions and example interfaces for the subjective evaluation tasks conducted on Prolific.
(top-left) Motion realism: participants compare two silent gesture animations and select which character gestures more like a real person.
(top-right) Speech-gesture alignment: participants compare identical gesture animations paired with different speech audio and select which better matches the movements.
(bottom-left) Boundary continuity: participants compare a continuous motion clip with a clip containing a generated junction and identify the continuous one.
(bottom-right) Gesture-style imitation: participants view a reference gesture clip and select which of two candidates more closely resembles its gesture style.
All tasks use five-level judgments and allow participants to indicate factors contributing to their choices.
}
\label{fig:supp_subjective_interfaces}
\end{figure*}

\section{Ethics and Reproducibility}
\label{sec:supp_ethics}
\paragraph{Human-subject evaluation.}
All subjective evaluations were conducted online through Prolific\footnote{\url{https://www.prolific.com/}} for scientific research purposes. Participation was voluntary, and participants were informed of the research purpose, study procedures, and data collection before taking part. Each study also explained the nature, sources, and generation methods of the stimuli. The stimuli consisted of short videos of computer-animated characters, with or without speech, and contained no graphic or violent content.

The evaluations comprised several independent studies, each lasting approximately 8--25 minutes. As illustrated in Fig.~\ref{fig:supp_subjective_interfaces}, participants completed four types of tasks: (i) comparing motion realism, (ii) assessing speech--gesture alignment, (iii) identifying continuous versus joined motion clips at segment boundaries, and (iv) comparing gesture style with a reference video. Each trial presented two videos, or a reference video and two candidates, depending on the task. Participants provided judgments on a five-level scale and selected factors contributing to their choices. The pairwise preference evaluations followed the GENEA protocol \cite{genea}.

The studies included attention checks, and participants were informed of the applicable exclusion criteria in advance. Participants were compensated through their Prolific accounts in accordance with the platform's payment requirements.

\paragraph{Ethical review and informed consent.}
The subjective evaluations involved non-invasive, minimal-risk perceptual studies using computer-animated videos. Formal ethical review was not required under the applicable local regulations.

Informed consent was obtained electronically before each study. Participants were informed of the research purpose, study procedures, and data collection. They were required to explicitly consent before proceeding to the evaluation tasks; otherwise, they exited the study without participating.

\paragraph{Participant information and privacy.}
Participants were not asked to provide names, contact details, or other directly identifying personal information. 
We recorded their responses and the time spent on each trial. During data collection, participants were identified using pseudonymous Prolific IDs, which were used for participant administration and payment processing. These identifiers were removed before analysis, and the evaluation results were analyzed without directly identifying participant information.

\paragraph{Reproducibility.}
We provide detailed descriptions of the datasets, preprocessing and filtering criteria, model architecture, training objectives, optimization settings, and generation procedures in the supplementary material. We also specify the evaluation protocols, metric definitions, reference-selection settings, and random sampling procedures.

To facilitate reproducibility and future research, we will publicly release our source code, training and evaluation scripts, configuration files, and supporting experimental data. This includes derived annotations, evaluation metadata, and generated samples, subject to the licensing requirements of the original datasets. 

\section{LLM Usage Statement}
In the supplementary material, ChatGPT and Claude are used to polish paragraphs, refine phrasing, and improve chart layout. 

\end{document}